\pdfoutput=1
\documentclass[11pt]{article}
\usepackage[T1]{fontenc}
\usepackage{lmodern}
\usepackage{amsmath,amssymb,amsthm,microtype}
\usepackage[margin=0.95in]{geometry}
\usepackage{booktabs}
\usepackage{enumitem}
\setlist{itemsep=2pt,topsep=4pt,parsep=0pt}
\makeatletter
\renewcommand\paragraph{\@startsection{paragraph}{4}{\z@}%
  {1.8ex \@plus0.5ex \@minus.2ex}%
  {-1em}%
  {\normalfont\normalsize\bfseries}}
\makeatother
\usepackage{tikz}
\usetikzlibrary{arrows.meta,positioning,decorations.pathreplacing,fit,backgrounds}
\usepackage{cite}
\usepackage[hidelinks]{hyperref}
\hypersetup{
  pdftitle={Dynamic Graph Orientation in O(log log n) Amortized Time},
  pdfauthor={Laxman Dhulipala}
}

\newtheorem{theorem}{Theorem}
\newtheorem{lemma}[theorem]{Lemma}
\newtheorem{proposition}[theorem]{Proposition}
\newtheorem{observation}[theorem]{Observation}

\newcommand{\Visit}{\textup{\textsc{Visit}}}
\newcommand{\arb}{\alpha}
\newcommand{\emp}[1]{\textbf{\emph{#1}}}

\title{Dynamic Graph Orientation in $O(\log\log n)$ Amortized Time}
\author{Laxman Dhulipala\\
University of Maryland\\
\texttt{laxman@umd.edu}}
\date{}

\begin{document}
\maketitle

\begin{abstract}
In 1999, Brodal and Fagerberg introduced an online algorithm that
maintains an orientation of a fully dynamic graph of arboricity at
most $\arb$ in which every vertex has $O(\arb)$ outgoing edges.
Whenever an edge insertion pushes a vertex above the outdegree
threshold, the algorithm flips all of its outgoing edges, repeating
until every vertex is within the threshold. They showed that this
online algorithm is $O(1)$-competitive with any offline algorithm
maintaining $O(\arb)$ outdegree, and gave an offline strategy
performing $O(\log n)$ amortized flips per update. 
In this paper, we show that Brodal and Fagerberg's algorithm maintains an $O(\arb)$ orientation while performing
$O(\log\log n)$ amortized flips and taking $O(\log\log n)$ amortized
time per update.
\end{abstract}

\section{Introduction}\label{sec:intro}

An edge orientation directs every edge of an undirected graph from one
endpoint to the other. Maintaining an orientation in which every vertex
has small outdegree is a standard primitive for dynamic sparse graphs.
Given a $k$-orientation (an orientation with maximum outdegree at most
$k$), testing whether two vertices are adjacent takes $O(k)$ time by
scanning their outgoing adjacency lists, and many dynamic graph data
structures build on such orientations.

Brodal and Fagerberg~\cite{bf} introduced the fully dynamic edge
orientation problem for graphs of bounded arboricity and proposed a
simple online algorithm. In this paper, we prove that their algorithm
runs in $O(\log\log n)$ amortized time per update.

\paragraph{Orientation background.}
Let $V$ be a fixed set of $n$ vertices. A simple undirected graph on
$V$ starts with no edges and undergoes $T\ge 1$ \emph{updates}, each
inserting an absent edge or deleting a present edge. We write
$G_0,G_1,\ldots,G_T$ for the sequence of \emph{snapshots}, where $G_0$
is empty and $G_t$ is the graph after the first $t$ updates.

The \emp{arboricity} of a graph $G=(V,E)$ is the smallest number of
forests whose union contains all of its edges. Throughout this paper, we assume that $\arb$ is a fixed integer $1\le \arb\le n$ such that every
snapshot $G_t$ has arboricity at most $\arb$, which implies
\begin{equation}\label{eq:arboricity}
  |E(G_t[W])| \le \arb|W|
  \qquad\text{for every $t\in\{0,\ldots,T\}$ and every $W\subseteq V$.}
\end{equation}

An edge \emp{orientation} directs every edge from one endpoint, its
\emph{tail}, to the other, its \emph{head}. The \emph{outdegree} of a
vertex is the number of edges having it as tail, and a
\emp{$k$-orientation} is an orientation in which every vertex has
outdegree at most $k$. Throughout, $\log$ denotes $\log_2$.

\paragraph{The Brodal--Fagerberg algorithm.}
Fix an outdegree threshold $\Delta$. Brodal and Fagerberg's online
algorithm~\cite{bf} maintains a $\Delta$-orientation as
follows. When an edge is inserted, the algorithm orients it arbitrarily. When an edge is deleted, the algorithm removes it. After an
insertion, while any vertex has outdegree strictly greater than
$\Delta$, the algorithm reverses all of its outgoing edges. Reversing
the outgoing edges of a vertex of outdegree $d$ performs $d$
\emp{edge flips} and increases the outdegree of each of its $d$
outgoing neighbors by one, which may push some of them above $\Delta$
and trigger further flips. 

Although the Brodal--Fagerberg algorithm was originally designed to represent sparse graphs with limited space, the concept of
maintaining a low-outdegree orientation has proved remarkably useful
and has led to many other dynamic graph algorithms and
extensions~\cite{bkkps21,bb20,bhnt15,bbdfgh,cc+24,chrt22,cnr23,cr22,ddgw26,dns26,gk25,htz,hnw20,hw,ks18,kkps14,kowalik,lsyds22,ns13,ossw18,ps16,sawlani20,sw18}.

\paragraph{Analysis of the Brodal--Fagerberg algorithm.}
Brodal and Fagerberg analyzed their algorithm in two steps.
First, a potential argument (see Lemma~\ref{lem:bf} below)
reduces the online work of their algorithm to the number of
edge flips in any \emph{offline} sequence of orientations
with a smaller outdegree bound. Second, they constructed an offline orientation with
$O(\log n)$ amortized flips per update by repairing each overfull
vertex along a single shortest directed path.

An open question in their paper was whether
$O(1)$ amortized flips per update is achievable. 
Kowalik~\cite{kowalik}
obtained the opposite endpoint of the trade-off, achieving
$O(\arb\log n)$ outdegree in $O(1)$ amortized update time. He, Tang, and Zeh~\cite{htz} interpolated between these two extremes
via a recursive offline construction. They divide time into phases,
partition vertices into frequently updated (hot) and infrequently
updated (cold) sets, direct crossing edges from cold into hot to
decouple the hot subproblem, and recurse on the hot vertices until at
most $O(\arb)$ remain. At each phase boundary, they rebuild the
orientation from scratch, paying $O(1)$ amortized flips per update
at each of the $O(\log(n/\arb))$ recursion levels. For
$O(\arb)$-orientations, this improves the offline bound to
$O(\log(n/\arb))$ amortized flips per update. Despite extensive
follow-on work on dynamic edge orientation over the next two decades,
no algorithm maintaining $O(\arb)$ outdegree achieved strictly
sub-logarithmic $o(\log n)$ amortized update time, even for constant
$\arb$.

In a recent breakthrough, Hiken and Wein~\cite{hw} gave the first sub-logarithmic
bound for small $\arb$, showing that an offline sequence of
$(5\arb-2)$-orientations exists with $O(\arb\log\log n)$ amortized
flips per update. This implies
$O(\arb\log\log n)$ amortized flips for the Brodal--Fagerberg
algorithm with threshold $11\arb$.
Like He, Tang, and Zeh, they organize time into a hierarchy of nested
intervals, associate each interval with a subset of vertices nested
inside its parent's subset, and direct edges from vertices outside
the subset into the subset to decouple each subproblem. They use a
binary tree of intervals and \emph{preserve} the existing orientation
across intervals rather than rebuilding from scratch. They repair
overfull vertices in batches along shortest directed paths, reducing
the $O(\log n)$ factor to $O(\log\log n)$ by bounding the total size
of the vertex subsets (see Section~\ref{sec:overview}). Their algorithm constructs
these vertex subsets \emph{bottom-up} from individual updates, and across
the hierarchy it requires $O(\arb T)$ repair steps, which
introduces the factor of $\arb$ in their bound.

\paragraph{Our result.}
We prove the first strictly sub-logarithmic amortized bound for the
Brodal--Fagerberg algorithm that holds for all arboricities~$\arb$.
Our offline construction combines the recursive decoupling
framework of He, Tang, and Zeh~\cite{htz} and the orientation-preserving
batched repair mechanism of Hiken and Wein~\cite{hw} with a new
\emph{top-down} hierarchy built by iterative degree peeling.
At each interval, peeling low-degree vertices whose edges can be
oriented once for the whole interval lets us recurse only on the dense
surviving core, so the recursive subproblems remain small and the
hierarchy requires only $O(T)$ repair steps in total. We obtain the
following result for the Brodal--Fagerberg algorithm.

\begin{theorem}\label{thm:main}
On a dynamic simple $n$-vertex graph starting empty whose arboricity
never exceeds an integer $\arb \in [1, n]$, the Brodal--Fagerberg
algorithm with threshold $9\arb$ maintains a $9\arb$-orientation using
$O\bigl(1 + \log(1 + \log(n/\arb))\bigr)$ amortized edge flips per
update. After $O(n)$ initialization, it runs in the same amortized
time per update.\footnote{Given edge pointers on deletions (or
expected time via hashing). Deleting by endpoints takes $O(\arb)$ time
(Section~\ref{sec:bf}).}
\end{theorem}

In particular, the amortized update bound is $O(\log\log n)$ for every
$\arb$ and drops to $O(1)$ when $\arb=\Omega(n)$. Combining our
offline bound with the reduction of Blelloch et~al.~\cite{bbdfgh} also
yields a parallel batch-dynamic $O(\arb)$-orientation algorithm with
$O(\log\log n)$ amortized expected work per update
(Section~\ref{sec:remarks}). The proof of our offline orientation bound
has been formally verified in Lean~4~\cite{lean}.

\begin{figure}[t]
\centering
\begin{tikzpicture}[font=\small, >={Stealth[length=5pt]}]
  \begin{scope}
    \draw[thick] (0,0) -- (5.6,0);
    \foreach \x/\lab in {0/$\ell$, 2.8/$m$, 5.6/$r$} {
      \draw[thick] (\x,-0.10) -- (\x,0.10);
      \node[below=3pt] at (\x,-0.10) {\lab};
    }
    \draw[decorate, decoration={brace, amplitude=4pt, mirror}, black!70]
      (0.06,-0.58) -- (2.74,-0.58)
      node[midway, below=4pt, font=\footnotesize] {left half $L$};
    \draw[decorate, decoration={brace, amplitude=4pt, mirror}, black!70]
      (2.86,-0.58) -- (5.54,-0.58)
      node[midway, below=4pt, font=\footnotesize] {right half $R$};

    \draw[dashed, black!45, thick] (2.8,0.14) -- (2.8,3.10);
    \node[above, black!70, font=\footnotesize] at (2.8,3.12)
      {shared snapshot $G_m$};

    \draw[very thick, black!55, densely dotted] (-0.55,0.68) -- (0,0.68);
    \draw[very thick, black!65] (0,0.68) -- (1.65,0.68);
    \fill[black!65] (1.65,0.68) circle (2.1pt);
    \node[above=2pt, font=\footnotesize, black!70] at (0.85,0.72)
      {live at $G_\ell$};

    \draw[very thick, teal!75!black] (0.45,1.52) -- (2.05,1.52);
    \fill[teal!75!black] (0.45,1.52) circle (2.1pt) (2.05,1.52) circle (2.1pt);
    \draw[very thick, teal!75!black] (3.45,1.52) -- (5.15,1.52);
    \fill[teal!75!black] (3.45,1.52) circle (2.1pt) (5.15,1.52) circle (2.1pt);
    \node[above=2pt, font=\footnotesize, teal!70!black] at (1.25,1.56)
      {edge $uv$};
    \node[above=2pt, font=\footnotesize, teal!70!black] at (4.30,1.56)
      {$uv$ reinserted};

    \draw[very thick, red!75!black] (0.75,2.40) -- (4.95,2.40);
    \fill[red!75!black] (0.75,2.40) circle (2.1pt) (4.95,2.40) circle (2.1pt);
    \node[above=2pt, font=\footnotesize, red!75!black] at (1.65,2.44)
      {in $\mathcal{G}_L$ and $\mathcal{G}_R$};
    \node[above=2pt, font=\footnotesize, red!75!black] at (3.95,2.44)
      {live at $G_m$};
  \end{scope}
  \node at (2.8,-1.52) {(a) Edges across a bisection of $I=[\ell,r]$};

  \begin{scope}[xshift=7.0cm, yshift=-0.42cm]
    \draw[rounded corners=10pt, thick, fill=gray!8]
      (0,0) rectangle (7.6,3.70);
    \node[anchor=north west] at (0.16,3.58) {$V_I$};
    \node[anchor=south west, font=\footnotesize] at (0.16,0.10)
      {peeled set $P_I$};

    \draw[rounded corners=8pt, thick, fill=blue!6]
      (2.70,0.32) rectangle (7.30,3.40);
    \node[anchor=north east] at (7.16,3.30) {core $C_I$};
    \node[font=\footnotesize, black!75] at (3.25,3.02) {$X_I$};

    \draw[thick, blue!65!black, fill=blue!16, fill opacity=0.50]
      (4.45,1.62) ellipse (1.15cm and 0.86cm);
    \draw[thick, red!70!black, fill=red!16, fill opacity=0.50]
      (5.75,1.62) ellipse (1.15cm and 0.86cm);
    \node[font=\footnotesize, blue!65!black] at (3.82,1.62) {$C_L$};
    \node[font=\footnotesize, red!70!black] at (6.38,1.62) {$C_R$};
    \node[font=\footnotesize] at (5.10,1.62) {$Y_I$};

    \fill (0.75,2.78) circle (2.1pt) coordinate (d1);
    \fill (1.78,2.22) circle (2.1pt) coordinate (d2);
    \fill (0.82,1.35) circle (2.1pt) coordinate (d3);
    \fill (1.82,0.88) circle (2.1pt) coordinate (d4);

    \fill (3.18,2.45) circle (2.1pt) coordinate (p1);
    \fill (4.05,2.10) circle (2.1pt) coordinate (p2);
    \fill (3.35,0.72) circle (2.1pt) coordinate (p3);

    \draw[->, thick, shorten >=2.8pt, shorten <=2.8pt] (d1) -- (d2);
    \draw[->, thick, shorten >=2.8pt, shorten <=2.8pt] (d3) -- (d2);
    \draw[->, thick, shorten >=2.8pt, shorten <=2.8pt] (d3) -- (d4);

    \draw[->, thick, orange!85!black, shorten >=2.8pt, shorten <=2.8pt]
      (d1) to[bend left=12] (p1);
    \draw[->, thick, orange!85!black, shorten >=2.8pt, shorten <=2.8pt]
      (d2) -- (p1);
    \draw[->, thick, orange!85!black, shorten >=2.8pt, shorten <=2.8pt]
      (d2) -- (p2);
    \draw[->, thick, orange!85!black, shorten >=2.8pt, shorten <=2.8pt]
      (d4) -- (p3);

    \draw[dashed, thick, black!50, shorten >=2.8pt, shorten <=2.8pt]
      (p1) -- (p2);

    \node[inner sep=0pt] (h1a) at (0.35,-0.34) {};
    \node[right=14pt of h1a, inner sep=0pt] (h1b) {};
    \draw[->, thick] (h1a) -- (h1b);
    \node[right=2pt of h1b, font=\footnotesize] (h1t) {inside $P_I$};
    \node[right=12pt of h1t, inner sep=0pt] (h2a) {};
    \node[right=14pt of h2a, inner sep=0pt] (h2b) {};
    \draw[->, thick, orange!85!black] (h2a) -- (h2b);
    \node[right=2pt of h2b, font=\footnotesize] (h2t) {crossing};
    \node[right=12pt of h2t, inner sep=0pt] (h3a) {};
    \node[right=14pt of h3a, inner sep=0pt] (h3b) {};
    \draw[dashed, thick, black!50] (h3a) -- (h3b);
    \node[right=2pt of h3b, font=\footnotesize] {inside $C_I$};
  \end{scope}
  \node at (10.8,-1.52) {(b) Peeling $\mathcal{G}_I[V_I]$ into $P_I$ and $C_I$};
\end{tikzpicture}
\caption{(a) Each edge in $\mathcal{G}_I$ (the multigraph of edges that
are live at any point in the interval $I$) is either live at $G_\ell$ or
inserted during $I$. Reinserting a pair $uv$ creates a second distinct
edge (the teal edges), yielding parallel edges in $\mathcal{G}_I$. Because each
edge's lifetime is contiguous, the same edge belongs to both
$\mathcal{G}_L$ and $\mathcal{G}_R$ only if it spans the midpoint and is
live at the shared snapshot $G_m$ (red edge). (b) Peeling
$\mathcal{G}_I[V_I]$ partitions $V_I$ into the peeled set $P_I$ and the core
$C_I$, which becomes the available vertex set of both children $L$ and $R$.
Edges touching $P_I$ (the reserved edges $M_I$ of Section~\ref{sec:hierarchy})
are oriented for the entire interval $I$, with crossing edges (orange)
pointing into $C_I$. Edges inside $C_I$ (the core edges $E_I$, dashed)
are deferred to the children. The region $X_I=C_I\setminus(C_L\cup C_R)$ holds core vertices that
drop out of both child cores, and $Y_I=C_L\cap C_R$ is the sibling
overlap.}
\label{fig:hierarchy}
\end{figure}
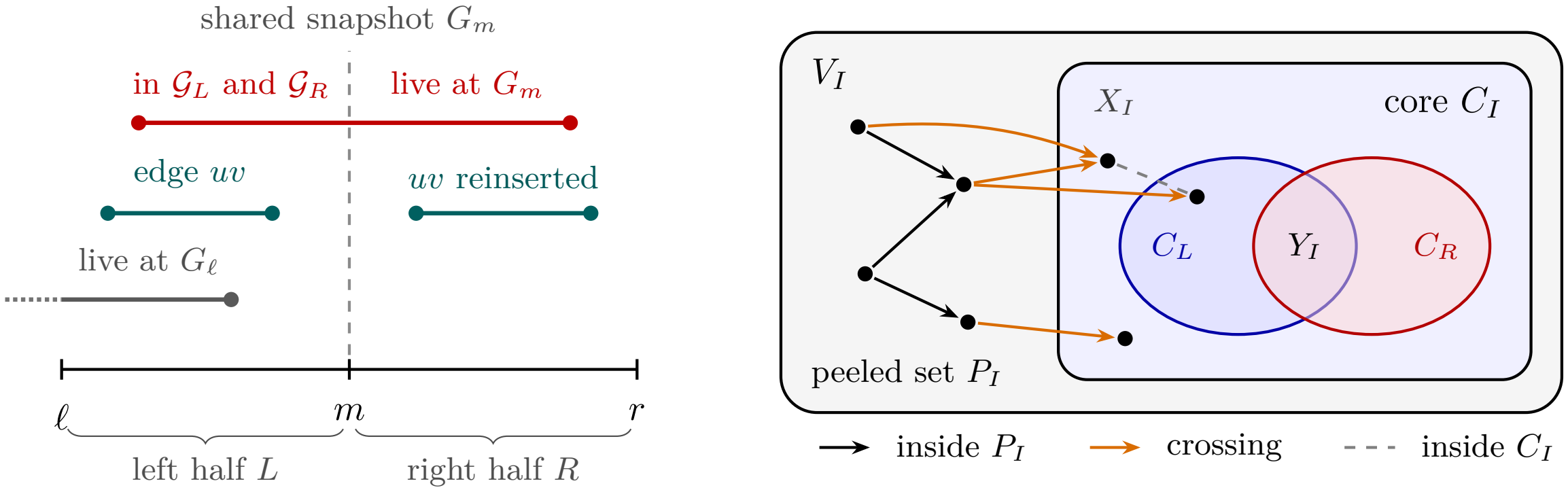

\subsection{Offline Algorithm Overview}\label{sec:overview}

By Brodal and Fagerberg's online-to-offline reduction (reproduced in
Section~\ref{sec:bf}), it suffices to show the existence of an offline
sequence $O_0,\ldots,O_T$ of $4\arb$-orientations with
$O(T(1+\log H))$ total flips, where $H = 1+\log(n/\arb)$ and newly
inserted edges may be oriented arbitrarily at no flip cost. We
construct this offline sequence by combining a top-down degree-peeling
hierarchy of time intervals with batched repairs of vertices with excess degree.

\paragraph{Top-down peeling hierarchy.}
The offline algorithm receives all the updates in advance. We pad the length of the update sequence to a power of
two and recursively bisect time into a binary tree of intervals.
Because the same pair of vertices may be inserted and deleted many
times, we treat each insertion as creating a distinct edge whose
\emph{lifetime} runs from that insertion until its deletion (or the end
of the sequence). For an interval $I$, let $\mathcal{G}_I$ be the multigraph of
all edges live at any point during $I$ (Figure~\ref{fig:hierarchy}(a)). Each interval $I$ in the tree
receives a set $V_I$ of \emph{available} vertices from its parent,
starting with $V_{\mathrm{root}}=V$. At interval $I$, we repeatedly peel
vertices of degree at most $3\arb$ from $\mathcal{G}_I[V_I]$, splitting $V_I$
into a \emph{peeled set} $P_I$ and a surviving \emph{core} $C_I$ in
which every vertex has degree greater than $3\arb$ (Figure~\ref{fig:hierarchy}(b)). 
If $|C_I|\le 4\arb$, then $I$ is a leaf. Otherwise we bisect $I$ into left
and right halves $L$ and $R$ with $V_L = V_R = C_I$.

Although the interval multigraph $\mathcal{G}_I[V_I]$ aggregates edges
across all of $I$ and can have arboricity much larger than $\arb$, the
peeled part $\mathcal{G}_I[P_I]$ has arboricity at most $3\arb$, and
the peeling order lets us orient all edges touching $P_I$ \emph{once}
for the entire interval. The dense core $\mathcal{G}_I[C_I]$ isolates
the remaining high-arboricity activity, so orientation decisions for
edges inside $C_I$ are deferred to the two shorter half-intervals. 

\paragraph{Building the orientation sequence.}
We build our offline orientation sequence $O_0,\ldots,O_T$ by performing a
chronological pre-order traversal of this tree. Because this top-down
sweep visits each interval before its children, ancestor intervals have
already directed every edge from previously peeled vertices into $V_I$,
so those edges add no outdegree in $V_I$ and can be ignored during $I$.
At interval $I$, consider the edges of $\mathcal{G}_I[V_I]$ touching $P_I$
(all edges inside $V_I$ incident to $P_I$ that are live at any point
during $I$). Directing each such edge away from whichever endpoint was
peeled earlier (treating vertices of $C_I$ as last) gives the
\emph{peeling orientation}, which points all crossing edges into $C_I$
and gives every vertex of $P_I$ outdegree at most $3\arb$. On entry to $I$, we fix the directions of these edges once for the
entire interval $I$. Crossing edges (orange arrows in
Figure~\ref{fig:hierarchy}(b)) point \emph{into} $C_I$, and edges
inside $P_I$ (black arrows) are directed so that every vertex of $P_I$
has outdegree at most $4\arb$ across all edges of $\mathcal{G}_I[V_I]$
touching it. We then recurse on $L$ and $R$ for the remaining edges
inside $C_I$, or direct them arbitrarily at a leaf (where
$|C_I|\le 4\arb$).

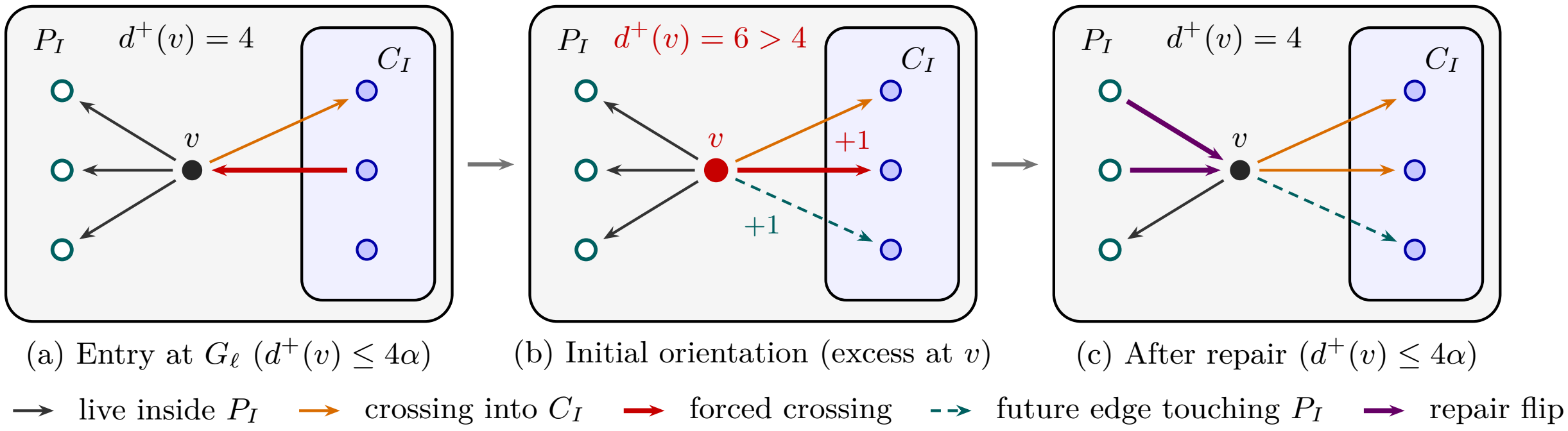
\begin{figure}[t]
\centering
\begin{tikzpicture}[font=\small, >={Stealth[length=4.5pt]},
    full/.style={circle, fill=black!85, inner sep=2.1pt},
    over/.style={circle, fill=red!78!black, inner sep=2.5pt},
    under/.style={circle, draw=teal!75!black, line width=1.1pt,
      fill=white, inner sep=2.0pt},
    corev/.style={circle, draw=blue!65!black, thick, fill=blue!22,
      inner sep=2.0pt},
    liveP/.style={->, thick, black!80, shorten >=2.5pt, shorten <=2.5pt},
    cross/.style={->, thick, orange!85!black, shorten >=2.5pt, shorten <=2.5pt},
    forced/.style={->, line width=1.45pt, red!78!black,
      shorten >=2.5pt, shorten <=2.5pt},
    future/.style={->, thick, densely dashed, teal!75!black,
      shorten >=2.5pt, shorten <=2.5pt},
    repaired/.style={->, line width=1.45pt, violet!80!black,
      shorten >=2.5pt, shorten <=2.5pt}]

  \begin{scope}[xshift=0.0cm]
    \draw[rounded corners=8pt, thick, fill=gray!8]
      (0,0) rectangle (4.60,3.25);
    \node[anchor=north west, font=\footnotesize] at (0.14,3.15) {$P_I$};
    \node[font=\footnotesize] at (1.86,2.92) {$d^+(v)=4$};
    \draw[rounded corners=6pt, thick, fill=blue!6]
      (3.05,0.22) rectangle (4.42,3.03);
    \node[anchor=north east, font=\footnotesize] at (4.34,2.96) {$C_I$};

    \node[under] (a)  at (0.58,2.38) {};
    \node[under] (b)  at (0.58,1.56) {};
    \node[under] (u)  at (0.58,0.74) {};
    \node[full]  (v)  at (1.92,1.56) {};
    \node[above=3pt, font=\footnotesize] at (v) {$v$};
    \node[corev] (c1) at (3.72,2.38) {};
    \node[corev] (c2) at (3.72,1.56) {};
    \node[corev] (c3) at (3.72,0.74) {};

    \draw[liveP]  (v) -- (a);
    \draw[liveP]  (v) -- (b);
    \draw[liveP]  (v) -- (u);
    \draw[cross]  (v) -- (c1);
    \draw[forced] (c2) -- (v);

    \node[font=\footnotesize] at (2.30,-0.34)
      {(a) Entry at $G_\ell$ ($d^+(v)\le 4\arb$)};
  \end{scope}

  \draw[->, line width=1.2pt, black!55] (4.76,1.62) -- (5.24,1.62);

  \begin{scope}[xshift=5.40cm]
    \draw[rounded corners=8pt, thick, fill=gray!8]
      (0,0) rectangle (4.60,3.25);
    \node[anchor=north west, font=\footnotesize] at (0.14,3.15) {$P_I$};
    \node[font=\footnotesize, red!78!black] at (1.86,2.92)
      {$d^+(v)=6>4$};
    \draw[rounded corners=6pt, thick, fill=blue!6]
      (3.05,0.22) rectangle (4.42,3.03);
    \node[anchor=north east, font=\footnotesize] at (4.34,2.96) {$C_I$};

    \node[under] (a)  at (0.58,2.38) {};
    \node[under] (b)  at (0.58,1.56) {};
    \node[under] (u)  at (0.58,0.74) {};
    \node[over]  (v)  at (1.92,1.56) {};
    \node[above=3pt, font=\footnotesize, red!78!black] at (v) {$v$};
    \node[corev] (c1) at (3.72,2.38) {};
    \node[corev] (c2) at (3.72,1.56) {};
    \node[corev] (c3) at (3.72,0.74) {};

    \draw[liveP]  (v) -- (a);
    \draw[liveP]  (v) -- (b);
    \draw[liveP]  (v) -- (u);
    \draw[cross]  (v) -- (c1);
    \draw[forced] (v) -- (c2)
      node[pos=0.82, above=1pt, font=\scriptsize, red!78!black] {$+1$};
    \draw[future] (v) -- (c3)
      node[pos=0.42, below left=-1pt, font=\scriptsize, teal!75!black] {$+1$};

    \node[font=\footnotesize] at (2.30,-0.34)
      {(b) Initial orientation (excess at $v$)};
  \end{scope}

  \draw[->, line width=1.2pt, black!55] (10.16,1.62) -- (10.64,1.62);

  \begin{scope}[xshift=10.80cm]
    \draw[rounded corners=8pt, thick, fill=gray!8]
      (0,0) rectangle (4.60,3.25);
    \node[anchor=north west, font=\footnotesize] at (0.14,3.15) {$P_I$};
    \node[font=\footnotesize] at (1.86,2.92) {$d^+(v)=4$};
    \draw[rounded corners=6pt, thick, fill=blue!6]
      (3.05,0.22) rectangle (4.42,3.03);
    \node[anchor=north east, font=\footnotesize] at (4.34,2.96) {$C_I$};

    \node[under] (a)  at (0.58,2.38) {};
    \node[under] (b)  at (0.58,1.56) {};
    \node[under] (u)  at (0.58,0.74) {};
    \node[full]  (v)  at (1.92,1.56) {};
    \node[above=3pt, font=\footnotesize] at (v) {$v$};
    \node[corev] (c1) at (3.72,2.38) {};
    \node[corev] (c2) at (3.72,1.56) {};
    \node[corev] (c3) at (3.72,0.74) {};

    \draw[repaired] (a) -- (v);
    \draw[repaired] (b) -- (v);
    \draw[liveP]    (v) -- (u);
    \draw[cross]    (v) -- (c1);
    \draw[cross]    (v) -- (c2);
    \draw[future]   (v) -- (c3);

    \node[font=\footnotesize] at (2.30,-0.34)
      {(c) After repair ($d^+(v)\le 4\arb$)};
  \end{scope}

  \begin{scope}[yshift=-0.92cm]
    \node[inner sep=0pt] (e1a) at (0.05,0) {};
    \node[right=12pt of e1a, inner sep=0pt] (e1b) {};
    \draw[->, thick, black!80] (e1a) -- (e1b);
    \node[right=2pt of e1b, font=\footnotesize] (e1t) {live inside $P_I$};

    \node[right=6pt of e1t, inner sep=0pt] (e2a) {};
    \node[right=12pt of e2a, inner sep=0pt] (e2b) {};
    \draw[->, thick, orange!85!black] (e2a) -- (e2b);
    \node[right=2pt of e2b, font=\footnotesize] (e2t) {crossing into $C_I$};

    \node[right=6pt of e2t, inner sep=0pt] (e3a) {};
    \node[right=12pt of e3a, inner sep=0pt] (e3b) {};
    \draw[->, line width=1.45pt, red!78!black] (e3a) -- (e3b);
    \node[right=2pt of e3b, font=\footnotesize] (e3t) {forced crossing};

    \node[right=6pt of e3t, inner sep=0pt] (e4a) {};
    \node[right=12pt of e4a, inner sep=0pt] (e4b) {};
    \draw[->, thick, densely dashed, teal!75!black] (e4a) -- (e4b);
    \node[right=2pt of e4b, font=\footnotesize] (e4t) {future edge touching $P_I$};

    \node[right=6pt of e4t, inner sep=0pt] (e5a) {};
    \node[right=12pt of e5a, inner sep=0pt] (e5b) {};
    \draw[->, line width=1.45pt, violet!80!black] (e5a) -- (e5b);
    \node[right=2pt of e5b, font=\footnotesize] (e5t) {repair flip};
  \end{scope}
\end{tikzpicture}
\caption{Fixing the edges touching $P_I$ on entry to an interval
$I=[\ell,r]$ with $\ell>0$, illustrated for $\arb=1$ (outdegree cap $4\arb=4$).
(a)~At snapshot $G_\ell$, vertex $v\in P_I$ already has $d^+(v)=4$
live outgoing edges, while a live crossing edge (red) points out of
$C_I$ into $v$.
(b)~Keeping live edges inside $P_I$ unchanged, flipping the outward
crossing edge into $C_I$, and adding a future edge (dashed teal,
directed by the peeling orientation) each add~$1$ to $d^+(v)$ and push
$v$ above $4\arb$ (red vertex). A future edge inside $P_I$ directed
out of $v$ adds~$1$ in the same way.
(c)~Flipping shortest directed paths inside $P_I$ (violet) to
underfull vertices (hollow teal) removes the excess while keeping all
crossing edges pointing into $C_I$ and leaving the remaining live edge
inside $P_I$ untouched.}
\label{fig:entry}
\end{figure}

At the root (and at any interval starting at time~$0$), $G_0$ is empty, so
no edges are live at the start and we simply use the $3\arb$ peeling
orientation at zero flip cost. At an interval $I = [\ell, r]$ with
$\ell > 0$, however, the sweep has already processed earlier intervals
to the left of $I$. Because each ancestor passes its core to
\emph{both} children, every vertex of $V_I$ also participated in those
earlier subtrees, so long-lived edges inside $V_I$ that remain live at
$G_\ell$ (such as the red edge in Figure~\ref{fig:hierarchy}(a))
already have an assigned direction from earlier in the sweep. In particular,
each vertex $v\in P_I$ can enter $I$ with up to $4\arb$ outgoing live
edges inside $V_I$. Reorienting all live edges inside $P_I$ to match the
peeling orientation could cost too many flips. Instead, we keep all
live edges inside $P_I$ in their current directions, flip any live
crossing edges currently pointing out of $C_I$ so that they point into
$C_I$, and direct the edges touching $P_I$ that will be inserted later
during $I$ (\emph{future} edges) using the peeling orientation. Because
$v\in P_I$ may already have outdegree $4\arb$ from its existing live
edges, each flipped crossing edge now leaving $v$ and each future edge
directed out of $v$ adds $1$ to $v$'s outdegree and can push it above
$4\arb$ (Figure~\ref{fig:entry}(a)--(b)). We eliminate all of this
excess together as a single batch by flipping shortest directed paths
inside $P_I$ (Figure~\ref{fig:entry}(c)). Next, we describe this batch
flipping procedure for repairing overfull vertices.

In terms of orchestrating flips in the offline orientations, all flips
at interval $I$ happen on entry at snapshot $G_\ell$ (before
step $\ell+1$). Specifically, we flip live crossing edges that currently
point out of $C_I$, together with the live edges inside $P_I$ that lie
on the repair paths. Future edges touching $P_I$ are not yet live at $G_\ell$, so
they require no flips and take their repaired directions when inserted.

\paragraph{Repairing overfull vertices.}
We now describe how a non-root interval $I = [\ell, r]$ eliminates its
initial excess inside $P_I$ at time $\ell$ when the interval starts,
following Hiken and Wein~\cite[Lemma~3.1]{hw}. Let $k_I$
be the total excess above outdegree $4\arb$ across all vertices of
$P_I$ on entry to $I$. Each repair step flips a shortest directed path
inside $P_I$ from an \emph{overfull} vertex ($d^+ > 4\arb$) to an
\emph{underfull} vertex ($d^+ < 4\arb$). Flipping a simple path lowers
the starting vertex's outdegree by~$1$, raises the ending vertex's
outdegree by~$1$ (to at most $4\arb$), and leaves all intermediate
outdegrees unchanged. Therefore, we need to find exactly $k_I$ repair
paths.

Because each edge on a repair path causes at most one flip, bounding
the flip cost comes down to bounding the lengths of these $k_I$ repair
paths. Peeling with threshold $3\arb$ ensures that every subset
$Z\subseteq P_I$ has at most $3\arb|Z|$ edges internal to $Z$ or
crossing into $C_I$ (Lemma~\ref{lem:interval}), whereas our orientations
allow outdegree $4\arb$. Using this $4/3$ slack in a multi-source BFS
from all overfull vertices inside $P_I$, we show that for every
$h\ge 0$, at most $3\arb|P_I|(3/4)^h$ of the $k_I$ repair paths exceed
length $h$ (Lemma~\ref{lem:paths}). Intuitively, while $j$ units of
excess remain (counting down from $k_I$ to $1$), the $j$ excess
outgoing edges force the first hop of the BFS to reach
$\Omega(j/\arb)$ vertices, and the $4/3$ slack grows the reached set
by a multiplicative factor of at least $4/3$ per hop until it hits an
underfull vertex, so only steps with small remaining excess $j$ can
produce long paths. (If the reader is familiar with Brodal and
Fagerberg's offline analysis~\cite{bf}, this is the same BFS expansion
argument, except that in their single-insertion setting we always have
$j=1$ across all $n$ vertices, so path lengths are bounded only by
$O(\log n)$.)

\paragraph{Properties of the peeling hierarchy.}
The repair argument above shows that at each non-root interval $I$, at most
$3\arb|P_I|(3/4)^h$ of the $k_I$ repair paths exceed length $h$.
Summing the total flip cost across the hierarchy therefore requires
global bounds on $\sum_{I\neq\mathrm{root}} \arb|P_I|$, $\sum_I k_I$,
and the total number of forced crossing flips.
We obtain these bounds by analyzing the peeling hierarchy. In
particular, we show that (1) the surviving cores $C_I$ have small total
size across the tree (which bounds
$\sum_{I\neq\mathrm{root}} \arb|P_I|$), and (2) both the forced crossing
flips and total excess $\sum_I k_I$ are $O(T)$.

\medskip\noindent\emph{Small total core size.} We first show that the
surviving cores satisfy
$\sum_{I\text{ non-leaf}} \arb|C_I| = O\bigl(T(1+\log(n/\arb))\bigr) = O(TH)$
(Lemma~\ref{lem:cores}). Because every non-root peeled set $P_I$ lies
inside its parent's core, this bound also implies that
$\sum_{I\neq\mathrm{root}} \arb|P_I| = O(TH)$.

Every vertex of a nonempty core $C_I$ has degree greater than
$3\arb$ in $\mathcal{G}_I[C_I]$, so $\mathcal{G}_I[C_I]$ contains more
than $\frac{3}{2}\arb|C_I|$ edges, of which at most $\arb|C_I|$ can be
live at the start of $I$ (by arboricity). More than
$\frac{1}{2}\arb|C_I|$ edges must therefore be inserted during $I$, so
$\arb|C_I| < 2t_I$, where $t_I$ is the length of $I$. Since every
non-leaf interval has $|C_I|>4\arb$, it follows that
$t_I > 2\arb^2$, and combining $\arb|C_I| < 2t_I$ with $|C_I| \le n$
gives $\arb|C_I| \le \min\{2t_I, \arb n\}$.

Non-leaf intervals of a given power-of-two length $t$ have
disjoint step sets within the padded stream of length $T' < 2T$, so
there are at most $2T/t$ of them, and their total contribution to
$\sum_{I\text{ non-leaf}} \arb|C_I|$ is at most
$(2T/t)\cdot \min\{2t, \arb n\} = 2T\cdot\min\{2, \arb n/t\}$.
For lengths $t$ strictly between $2\arb^2$ and $\arb n$, each level
contributes at most $4T$. Because the ratio
$\arb n / (2\arb^2) = n/(2\arb)$ cancels a factor of $\arb$, at most
$\log(n/\arb)$ power-of-two lengths lie in this range, contributing
$O(T\log(n/\arb))$ in total. For lengths $t \ge \arb n$, the per-level
bound $2T\cdot (\arb n/t)$ halves as $t$ doubles and sums geometrically
to $O(T)$.

\medskip\noindent\emph{Linear total excess.} We next explain why both
the total number of forced crossing flips and the total excess
$\sum_I k_I$ across the hierarchy are $O(T)$
(Lemmas~\ref{lem:count} and~\ref{lem:entry}). Since every vertex enters
an interval $I$ with outdegree at most $4\arb$, each unit of excess above
$4\arb$ is caused by either a future edge touching $P_I$ or a forced
crossing flip into $C_I$ (see Figure~\ref{fig:entry}(b)). To bound the total excess, it therefore suffices to bound both of these counts by
$O(T)$, summed over the tree.

Each of the at most $T$ inserted edges is fixed as a future edge at
most once, at the unique interval along the root-to-leaf path
containing its insertion where one of its endpoints is first peeled.
Hence the total number of future edges touching $P_I$ across all
intervals is at most $T$. 

For forced crossing flips, consider a non-root interval $I$ with
sibling $I'$, and let $(u \to v)$ be a live edge pointing out of $C_I$
into $P_I$ that must be flipped into $C_I$. Both endpoints lie in the
parent's core, and because $v \in P_I$ already lies outside $C_I$, the
edge is not in $I$'s core. Either $u$ also belongs to the sibling's core
(putting $u$ in the sibling overlap $C_I \cap C_{I'}$), or $u$ is absent
from $C_{I'}$ as well, so the edge belongs to the parent's core but to
neither child's core (a \emph{terminal} core edge). In the first case,
$u$ has outdegree at most $4\arb$ on entry, so each parent contributes
at most $4\arb|C_I \cap C_{I'}|$ such flips to $I$. In the second case,
each flip at $I$ uses a distinct terminal core edge of the parent, so
each terminal core edge is charged at most once per child.

We show that summing over all non-leaf intervals $I$ (with
children $L$ and $R$), both $\sum_{I\text{ non-leaf}} \arb|C_L\cap C_R|$
and the total number of terminal core edges are $O(T)$ across the
hierarchy (Lemma~\ref{lem:count}). Intuitively, because cores only
shrink down the tree, we can track copies of vertices and edges moving
top-down from the at most $T$ edges at the root. When a vertex
branches into both child cores $C_L \cap C_R$, it creates one extra
vertex copy. Every edge duplicated into both child cores must be live
at the midpoint snapshot $G_m$, so arboricity caps duplication at $\arb$
new edge copies per branching vertex. Conversely, every vertex copy
(both those starting at the root and each extra copy created at a
branch) must eventually drop out of the cores, at latest at a leaf. At
dropout, its core degree greater than $3\arb$ removes at least
$\frac{3}{2}\arb$ edge copies per vertex as terminal core edges,
splitting each terminal edge between its two endpoints.

Each branching vertex therefore creates at most $\arb$ edge
copies while its extra vertex copy eventually removes at least
$\frac{3}{2}\arb$, leaving a net deficit of at least $\frac{1}{2}\arb$
edges per branch that must be supplied by the at most $T$ edges at the
root. This caps $\sum_{I\text{ non-leaf}} \arb|C_L\cap C_R|$ at $2T$.
Since every terminal core edge is an edge copy that either started at
the root (at most $T$) or was created at a branch (at most
$\sum_{I\text{ non-leaf}} \arb|C_L\cap C_R| \le 2T$), the total number
of terminal core edges is at most $3T$ as well.

\paragraph{Putting it all together.}
We now combine the repair argument with the core-size and
total-excess bounds to bound the total number of offline flips (Section~\ref{sec:flips}). In particular, the total number of
flips made by our offline algorithm is at most the number of forced crossing flips plus the
total number of edges across all repair paths. By the linear total
excess bound we sketched above, there are $O(T)$ forced crossing flips and
$\sum_I k_I = O(T)$ repair paths across the hierarchy. It remains to bound the number of flips incurred by flipping along the lengths of the repair paths.

To bound the total length of the $O(T)$ repair paths,
set $h_0 = \lceil\log_{4/3} H\rceil$, so that $(3/4)^{h_0} \le 1/H$.
The first $h_0$ edges of all $O(T)$ repair paths account for at most
$h_0 \cdot O(T) = O\bigl(T(1+\log H)\bigr)$ edges in total.

For the remaining edges beyond step $h_0$, fix any $h \ge h_0$. A
repair path has an $(h+1)$-st edge only if its length exceeds $h$.
Since the root needs no repairs and
$\sum_{I\neq\mathrm{root}} \arb|P_I| = O(TH)$ by the core-size bound,
summing our per-interval bound $3\arb|P_I|(3/4)^h$ over all non-root
intervals shows that at most $O\bigl(TH(3/4)^h\bigr)$ repair paths across the entire tree
exceed length $h$. Because $(3/4)^{h_0} \le 1/H$, this count is already $O(T)$ at
$h = h_0$ and shrinks by a factor of $3/4$ for each larger $h$, so
summing over all lengths $h \ge h_0$ adds only $O(T)$ more edges.

Combining both sets of repair-path edges with the $O(T)$ forced
crossing flips gives
$O\bigl(T(1+\log H)\bigr) = O\bigl(T(1+\log(1+\log(n/\arb)))\bigr)$
offline flips in total (Proposition~\ref{prop:offline}). Applying
Brodal and Fagerberg's reduction (Lemma~\ref{lem:bf}) then yields
Theorem~\ref{thm:main}.

\paragraph{Organization.}
Section~\ref{sec:bf} reviews Brodal and Fagerberg's reduction and
reduces Theorem~\ref{thm:main} to an offline bound
(Proposition~\ref{prop:offline}). Sections~\ref{sec:hierarchy}
and~\ref{sec:offline} construct the peeling hierarchy and prove
Proposition~\ref{prop:offline}. Section~\ref{sec:remarks} discusses immediate dynamic applications and
extensions to acyclic orientations and forest decompositions, loopless
multigraphs, and parallel batch-dynamic orientation.

\section{Reducing Online Work to Offline Flips}\label{sec:bf}

An \emp{offline sequence} $O_0,O_1,\ldots,O_T$ specifies an
orientation $O_t$ of each snapshot $G_t$ and may depend on the entire
update stream. A \emp{flip} is a pair $(t,e)$ with $t\in\{1,\ldots,T\}$
such that the edge $e$ is present in both $G_{t-1}$ and $G_t$ and has
different directions in $O_{t-1}$ and $O_t$. Choosing the initial
direction of a newly inserted edge does not count as a flip. We refer
to direction changes made by the online algorithm as \emph{online
flips} when distinguishing them from offline flips.

We rely on the following offline-to-online reduction of Brodal and
Fagerberg~\cite[Lemma~1]{bf} and include its short proof for
completeness.

\begin{lemma}[Brodal and Fagerberg~{\cite[Lemma~1]{bf}}]\label{lem:bf}
Suppose there exists an offline sequence $O_0,\ldots,O_T$ of
$4\arb$-orientations with $F$ flips in total. Then the
Brodal--Fagerberg algorithm with threshold $9\arb$ terminates after
each update and performs at most $9(T+F)$ online flips in total.
\end{lemma}

\begin{proof}
While the current graph is $G_t$, call a live edge \emph{bad} if the
online algorithm's orientation and $O_t$ give it opposite directions,
and \emph{good} otherwise. Let $\Phi$ be the number of bad edges.
Initially $G_0$ is empty, so $\Phi=0$, and $\Phi$ is always a
nonnegative integer.

Only updates can increase $\Phi$. At update $t$, the graph changes by
one edge and the reference orientation advances from $O_{t-1}$ to
$O_t$. An insertion adds at most one bad edge (a deletion cannot
increase $\Phi$), and each flip at step $t$ turns at most one good
edge bad. Across all $T$ updates, the total increase of $\Phi$ is at
most $T+F$.

Now hold $O_t$ fixed during the flips made by the online algorithm following update $t$, and
consider a step of the online algorithm that flips all outgoing edges of a vertex $u$ whose
current outdegree is $d > 9\arb$. At most $4\arb$ of the $d$ outgoing
edges of $u$ are also oriented out of $u$ in $O_t$, so at most $4\arb$ of them
are good and at least $d-4\arb$ are bad. Flipping these $d$ edges
exchanges good and bad among them. Therefore $\Phi$ decreases by at
least
\[
  (d-4\arb) - 4\arb \;=\; d - 8\arb \;>\; \frac{d}{9}.
\]
Because $d \ge 9\arb+1$ and
$\arb\ge 1$, $\Phi$ drops by at least $\arb+1 \ge 2$ on every
such step. Since $\Phi\ge 0$, only finitely many such steps can occur after
each update. Finally, the total decrease of $\Phi$ cannot exceed its
total increase $T+F$, and each online step flipping $d$ edges decreases $\Phi$ by
at least $d/9$, so the total number of online flips is at most $9(T+F)$.
\end{proof}

More generally, this result applies to any flipping threshold $\Delta$
and offline outdegree bound $\delta$ with $\Delta\ge 2\delta$, with
the factor $(\Delta+1)/(\Delta+1-2\delta)$ in place of $9$~\cite[Lemma~1]{bf}.

\paragraph{Implementation and running time.}
Represent each live edge by a record storing its endpoints and current
direction, and keep the records of each vertex's outgoing edges in a
doubly linked list together with its outdegree. Keep the vertices of
outdegree above $9\arb$ on a stack. A vertex is pushed onto the stack when its outdegree increases from
$9\arb$ to $9\arb+1$ and popped when its outgoing edges are flipped.
During an insertion's flip cascade, no deletions occur and flipping
other vertices can only increase a waiting vertex's outdegree, so a
pushed vertex's outdegree stays above $9\arb$ until it is popped (when
it drops to $0$). Every vertex of outdegree above $9\arb$ therefore
appears on the stack exactly once. Initialization takes $O(n)$ time, and each insertion,
each deletion given a pointer to its edge record, and each flip takes
$O(1)$ time. If the algorithm performs $R$ flips in total, its running
time is therefore $O(n + T + R)$. If a deletion specifies only the
endpoints of the edge, scanning their two outgoing lists of length at
most $9\arb$ finds the record deterministically in $O(\arb)$
time~\cite[Section~4]{bf}, or a hash table over live edges locates it
in $O(1)$ expected time.

\medskip
The rest of the paper proves the following offline bound.

\begin{proposition}\label{prop:offline}
Let $H = 1 + \log(n/\arb)$. There exists an offline sequence
$O_0,\ldots,O_T$ of $4\arb$-orientations with $O(T(1+\log H))$ flips.
\end{proposition}

Combining Proposition~\ref{prop:offline} with Lemma~\ref{lem:bf} and
the implementation above immediately yields Theorem~\ref{thm:main}.
Tracking the constants in the proof of Proposition~\ref{prop:offline}
gives at most $T\bigl(118 + 23\lceil\log_{4/3} H\rceil\bigr)$ offline
flips. Our Lean~4 formalization~\cite{lean} verifies both
Proposition~\ref{prop:offline} and this explicit constant bound.

\section{The Peeling Hierarchy}\label{sec:hierarchy}

In this section, we build the top-down peeling hierarchy over the update
stream and establish the properties used by the sweep in
Section~\ref{sec:offline}. Each interval in the hierarchy collects the
edges live during that interval among its available vertices and
repeatedly peels vertices of degree at most $3\arb$. It reserves all
edges touching the peeled vertices, and whenever the surviving core has
more than $4\arb$ vertices, it passes that core to its two
half-intervals. The hierarchy satisfies the following properties:
\begin{itemize}
  \item \emph{Peeling sparsity.} At each interval, the reserved edges
  admit a $3\arb$-orientation pointing every crossing edge into the
  core. In particular, for any $k$ peeled vertices, at most $3\arb k$
  reserved edges have both endpoints among those $k$ vertices and the
  core (Lemma~\ref{lem:interval}).
  \item \emph{Unique reservation.} Every edge live during an interval
  either stays inside the interval's core or is reserved once on the
  path from the root to that interval (Observation~\ref{obs:once}).
  \item \emph{Bounded overlaps and terminations.} When an interval
  splits, a core vertex may survive into both child cores. An edge with
  both endpoints in a core terminates when it reaches a leaf or drops
  out of both child cores. Across the entire hierarchy, vertices appear
  in both child cores of a split at most $2T/\arb$ times in total, and
  such core edges terminate at most $3T$ times (Lemma~\ref{lem:count}).
  \item \emph{Small total core size.} Across all non-leaf intervals, the
  surviving cores contain $O(TH/\arb)$ vertices in total, where
  $H = 1 + \log(n/\arb)$ (Lemma~\ref{lem:cores}).
\end{itemize}
Next, we formalize the peeling hierarchy and its properties.

\paragraph{Steps and intervals.}
Let $T' = 2^{\lceil\log T\rceil}$, so that $T \le T' < 2T$. Append
$T'-T$ \emph{idle} updates that leave the graph unchanged, setting
$G_t = G_T$ for $T < t \le T'$. The $t$-th update of this extended
sequence is called \emph{step $t$}, and it transforms $G_{t-1}$ into
$G_t$.

An \emph{interval} is a pair $I = [\ell, r]$ of integers with
$0 \le \ell < r \le T'$. It contains the snapshots
$G_\ell, G_{\ell+1}, \ldots, G_r$ and the steps
$\ell+1, \ldots, r$, and its \emph{length} is $t_I = r - \ell$. When
$t_I$ is even, we \emph{bisect} $I$ at its midpoint $m = (\ell+r)/2$
into the \emph{left half} $L = [\ell, m]$ and the \emph{right half}
$R = [m, r]$. Every step of $I$ belongs to exactly one half, and $G_m$
is the unique snapshot contained in both halves.

\paragraph{Interval multigraphs.}
An edge between the same pair of vertices may be inserted and deleted
many times. We treat each insertion as creating a distinct edge whose
\emph{lifetime} runs from its insertion until its next deletion (or the
end of the sequence). Specifically, an edge inserted at step $s$ is
\emph{live} at snapshots $G_s, \ldots, G_{d-1}$ if it is deleted at
step $d$, and at $G_s, \ldots, G_{T'}$ if it is never deleted. At any
fixed snapshot $G_t$, the live edges correspond one-to-one to the edges
of $G_t$. Because $G_0$ is empty and only the $T$ non-idle updates can
insert edges, at most $T$ edges are created in total.

For an interval $I = [\ell, r]$, let $\mathcal{G}_I$ be the multigraph on $V$
containing every edge that is live at some snapshot of $I$. If a pair
$uv$ is deleted and reinserted during $I$, its two insertions appear as
parallel edges in $\mathcal{G}_I$ (Figure~\ref{fig:hierarchy}(a)). We use two
properties of these interval multigraphs:
\begin{enumerate}[label=(L\arabic*),leftmargin=3em]
  \item\label{prop:L1} For every $W\subseteq V$, at most $\arb|W| + t_I$
  edges of $\mathcal{G}_I$ have both endpoints in $W$. Indeed, each edge of
  $\mathcal{G}_I[W]$ is either live at $G_\ell$ (at most $\arb|W|$ edges
  by~\eqref{eq:arboricity}) or inserted at one of the $t_I$ steps of
  $I$ (at most $t_I$ edges).
  \item\label{prop:L2} If $I$ is bisected at $m$ into $L$ and $R$,
  then every edge of $\mathcal{G}_L$ or $\mathcal{G}_R$ belongs to $\mathcal{G}_I$, and every edge
  belonging to both $\mathcal{G}_L$ and $\mathcal{G}_R$ is live at $G_m$. The second claim
  holds because the snapshots at which an edge is live are consecutive.
\end{enumerate}

\paragraph{Peeling.}
For a vertex subset $W\subseteq V$, write $\mathcal{G}_I[W]$ for the
sub-multigraph of $\mathcal{G}_I$ consisting of all edges with both endpoints in
$W$. To \emp{peel} $\mathcal{G}_I[W]$, repeatedly select a remaining vertex
whose degree among the remaining vertices is at most $3\arb$ (counting
parallel edges with multiplicity) and remove it along with its
incident edges, stopping when no such vertex exists. Every surviving
vertex then has degree strictly greater than $3\arb$ in the remaining
multigraph. The surviving vertex set is also called the $(3\arb+1)$-core of $\mathcal{G}_I[W]$~\cite{seidman}. Finding the $k$-core by iterative degree
removal (peeling) goes back to Matula and Beck~\cite{mb}.

\paragraph{The hierarchy and reserved edges.}
We build a rooted binary tree of intervals, called the
\emp{hierarchy}. Each interval $I$ in this tree is equipped with a
set $V_I\subseteq V$ of \emp{available} vertices.
\begin{itemize}
  \item The root is the full interval $[0,T']$ with all vertices
  available ($V_{\mathrm{root}} = V$).
  \item At an interval $I$, peel $\mathcal{G}_I[V_I]$ and fix one
  removal order for later use. Let $C_I\subseteq V_I$ be the surviving
  \emp{core} and let $P_I = V_I\setminus C_I$ be the \emp{peeled set}.
  \item If $|C_I|\le 4\arb$, then $I$ is a \emph{leaf}. Otherwise
  ($|C_I|>4\arb$), $I$ is a \emph{non-leaf} interval. We bisect $I$
  into children $L$ and $R$ and pass $C_I$ as the available set to both
  children, setting $V_L = V_R = C_I$.
\end{itemize}
Because $C_L\subseteq V_L = C_I$ and $C_R\subseteq V_R = C_I$, the
cores are nested down the tree ($C_L\cup C_R\subseteq C_I$). Since $T'$ is a power of two, every interval in the hierarchy has
power-of-two length. By Lemma~\ref{lem:interval}(i) below, any non-leaf
interval $I$ satisfies $t_I > \frac{1}{2}\arb|C_I| > 2\arb^2 \ge 2$, so
$t_I \ge 4$ and $I$ can always be bisected.

At an interval $I$, the edges of $\mathcal{G}_I[V_I]$ partition into two sets
(Figure~\ref{fig:hierarchy}(b)). Those with both endpoints in the core
$C_I$ form the set $E_I = E(\mathcal{G}_I[C_I])$ and are deferred to the
children of $I$. All other edges of $\mathcal{G}_I[V_I]$ have at least one
endpoint in $P_I$. We say these edges are \emp{reserved at $I$},
and we write $M_I$ for the multigraph on $V_I$ that they form. An edge
of $M_I$ is a \emp{crossing} edge if one endpoint lies in $P_I$ and
the other in $C_I$, and it lies \emph{inside $P_I$} if both endpoints
lie in $P_I$. Table~\ref{tab:notation} summarizes all notation
associated with an interval $I$.

\begin{table}[t]
\centering
\small
\begin{tabular}{@{}ll@{}}
\toprule
Symbol & Meaning at an interval $I=[\ell,r]$ in the hierarchy (children $L, R$ if non-leaf) \\
\midrule
$t_I$ & length of $I$, i.e., number of steps $r-\ell$ \\
$\mathcal{G}_I$ & multigraph of all edges live at some snapshot of $I$ \\
$V_I$ & available vertices ($V$ at the root, the parent's core elsewhere) \\
$C_I$, $P_I$ & core and peeled set obtained by $3\arb$-peeling $\mathcal{G}_I[V_I]$ (partition of $V_I$) \\
$E_I$ & core edges: edges of $\mathcal{G}_I[V_I]$ with both endpoints in $C_I$ \\
$M_I$ & reserved edges: edges of $\mathcal{G}_I[V_I]$ with at least one endpoint in $P_I$ \\
$X_I$, $N_I$ & terminal vertices of $C_I$ and edges of $E_I$ (absent from $L$ and $R$, equal to $C_I, E_I$ at leaves) \\
$Y_I$ & sibling overlap $C_L\cap C_R$ (for non-leaf $I$) \\
$\pi_I$ & valid orientation of $M_I$ satisfying (P1)--(P2) (Section~\ref{sec:offline}) \\
$f_I$, $w_I$, $k_I$ & counts of future edges, forced crossing edges, and initial excess at $I$ (Section~\ref{sec:repair}) \\
\bottomrule
\end{tabular}
\caption{Summary of objects attached to an interval $I$ in the hierarchy.}
\label{tab:notation}
\end{table}

\begin{lemma}[Properties of a single interval]\label{lem:interval}
Let $I$ be any interval in the hierarchy.
\begin{enumerate}[label=(\roman*)]
  \item If $C_I\neq\varnothing$, then $\arb|C_I| < 2t_I$.
  \item Directing each edge of $M_I$ away from whichever endpoint was
  peeled earlier (treating vertices of $C_I$ as peeled last) yields an
  orientation, called the \emp{peeling orientation}, in which every
  crossing edge points into $C_I$ and every vertex of $P_I$ has
  outdegree at most $3\arb$. In particular, for every subset
  $Z\subseteq P_I$,
  \begin{equation}\label{eq:sparse}
    \text{at most $3\arb|Z|$ edges of $M_I$ have both endpoints in
    $Z\cup C_I$.}
  \end{equation}
\end{enumerate}
\end{lemma}

\begin{proof}
(i) Every vertex in $C_I$ has degree strictly greater than $3\arb$ in
$\mathcal{G}_I[C_I]$, so summing degrees over $C_I$ gives $2|E_I| > 3\arb|C_I|$.
Combining this with $|E_I|\le \arb|C_I|+t_I$ from~\ref{prop:L1} gives
$\frac{1}{2}\arb|C_I| < t_I$.

(ii) Vertices of $C_I$ are never peeled, so every crossing edge has
its $P_I$-endpoint peeled first and therefore points into $C_I$. When a
vertex $v\in P_I$ is removed during peeling, at most $3\arb$ edges remain
between $v$ and the unpeeled vertices, and these are the edges
of $M_I$ with tail $v$ in the peeling orientation. Finally, every edge
of $M_I$ with both endpoints in $Z\cup C_I$ has at least one endpoint
in $Z$ (since $M_I$ contains no edges with both endpoints in $C_I$), so
its tail in the peeling orientation lies in $Z$. Summing outdegrees
over $Z$ yields at most $3\arb|Z|$ such edges.
\end{proof}

\begin{observation}[Each edge is reserved at most once per path]\label{obs:once}
Let $I$ be an interval in the hierarchy and let $e$ be an edge of
$\mathcal{G}_I$. Then either both endpoints of $e$ lie in $C_I$ and $e$
is not reserved at any interval on the path from the root to $I$
(inclusive), or at least one endpoint of $e$ lies outside $C_I$ and $e$
is reserved at a unique interval on the path from the root to $I$
(inclusive).
\end{observation}

\begin{proof}
Every interval $K$ on the path from the root to $I$ contains the
snapshots of $I$, so $e$ is an edge of $\mathcal{G}_K$. Follow this path
down from the root, where both endpoints of $e$ are available in
$V_{\mathrm{root}}=V$. At any interval $K$ where both endpoints lie in $V_K$, either both lie
in $C_K$ (so $e$ is not reserved at $K$ and both remain available in
the next interval along the path), or at least one endpoint lies in
$P_K = V_K\setminus C_K$. In the latter case $e$ is reserved at $K$ and
cannot be reserved at any proper descendant of $K$, since that endpoint
is no longer available there.
\end{proof}

\paragraph{Terminal core vertices, terminal core edges, and tree counting.}
For a non-leaf interval $I$ with children $L$ and $R$, define
\[
  X_I = C_I\setminus(C_L\cup C_R),
  \qquad
  N_I = E_I\setminus(E_L\cup E_R),
  \qquad
  Y_I = C_L\cap C_R.
\]
For a leaf $I$, set $X_I = C_I$ and $N_I = E_I$ (equivalently, treat
the missing child sets as empty). Looking top-down, $X_I$ and $N_I$
are the core vertices and core edges that \emp{terminate at $I$}
(they belong to $I$'s core but drop out of both children's cores), and
$Y_I$ is the \emp{overlap} of the children's cores. 

In Section~\ref{sec:entry}, every forced crossing flip at a child charges
either to its parent's overlap $Y_I$ or to a terminal core edge in
$N_I$. The next lemma shows that both $\arb|Y_I|$ and $|N_I|$ sum to
$O(T)$ across the entire hierarchy. Its proof relates the two sums
through the terminal vertex sets $X_I$, because each overlap vertex in
$Y_I$ adds a later termination and each terminating vertex in $X_I$
forces more than $3\arb$ incident edges into $N_I$.

\begin{lemma}[Overlaps and terminal core edges]\label{lem:count}
Summed over all intervals in the hierarchy,
\[
  \sum_{I\text{ non-leaf}} \arb|Y_I| \;\le\; 2T
  \qquad\text{and}\qquad
  \sum_{I} |N_I| \;\le\; 3T.
\]
\end{lemma}

\begin{proof}
Write $x = \sum_I |X_I|$, $y = \sum_{I\text{ non-leaf}} |Y_I|$, and
$N = \sum_I |N_I|$. We bound both $y$ and $N$ by sandwiching $N$ between
$\frac{3}{2}\arb x$ and $T + \arb x$.

Whenever each interval $I$ carries a finite set $A_I$ with
$A_L\cup A_R\subseteq A_I$ for every non-leaf interval $I$ with children
$L, R$ (treating $A_L = A_R = \varnothing$ at leaves), every element
appearing anywhere in the hierarchy lies in $A_{\mathrm{root}}$, and the
intervals containing that element form a rooted binary subtree. The
leaves of this tree are the intervals where the element terminates
(absent from both children, or at a hierarchy leaf), and its branching
intervals are the non-leaf intervals where it enters both children. In
any rooted binary tree, the number of leaves equals $1$ plus the number
of branching intervals. More formally, summing over all elements of
$A_{\mathrm{root}}$, this argument shows that
\[
  \sum_{I} \bigl|A_I\setminus(A_L\cup A_R)\bigr|
  \;=\; |A_{\mathrm{root}}|
        + \sum_{I\text{ non-leaf}} |A_L\cap A_R|.
\]

Applying this identity to $A_I = C_I$ (since $C_L\cup C_R\subseteq C_I$)
gives $x = |C_{\mathrm{root}}| + y$, so $y \le x$. By~\ref{prop:L2} and
$C_L\cup C_R\subseteq C_I$, the core edge sets are also nested
($E_L\cup E_R\subseteq E_I$), so applying the same identity to
$A_I = E_I$ gives
\[
  N \;=\; |E_{\mathrm{root}}|
          + \sum_{I\text{ non-leaf}} |E_L\cap E_R|.
\]
Here $|E_{\mathrm{root}}| \le T$, because at most $T$ edges are inserted
in the entire stream. At each non-leaf interval $I$ with midpoint $m$,
every edge in $E_L\cap E_R$ has both endpoints in $Y_I = C_L\cap C_R$
and appears in both $\mathcal{G}_L$ and $\mathcal{G}_R$, so
by~\ref{prop:L2} it is live at $G_m$. Hence
$E_L\cap E_R \subseteq E(G_m[Y_I])$, which gives
$|E_L\cap E_R| \le \arb|Y_I|$ by~\eqref{eq:arboricity}. Summing over
non-leaf intervals yields $N \le T + \arb y \le T + \arb x$.

For the lower bound, let $v\in X_I$. Because $v\in C_I$, it is incident
to more than $3\arb$ edges of $E_I$. None of these edges belongs to
$E_L$ or $E_R$, since $v\notin C_L$ and $v\notin C_R$, so all of them lie
in $N_I$. Summing over $v\in X_I$ counts each edge of $N_I$ at most
twice (once for each endpoint), so $3\arb|X_I| \le 2|N_I|$. Summing over
all intervals $I$ yields $\frac{3}{2}\arb x \le N$.

Combining $\frac{3}{2}\arb x \le N \le T + \arb x$ gives
$\frac{1}{2}\arb x \le T$, so $\arb y \le \arb x \le 2T$ and
$N \le T + \arb x \le 3T$.
\end{proof}

Next, we bound the total core size across all non-leaf intervals,
which controls the sum of peeled-set sizes in the repair-path
analysis of Section~\ref{sec:flips}.

\begin{lemma}[Total size of the cores]\label{lem:cores}
Let $H = 1 + \log(n/\arb)$. Then
\[
  \sum_{I\text{ non-leaf}} \arb|C_I| \;=\; O(TH).
\]
\end{lemma}

\begin{proof}
Consider any non-leaf interval $I$. By the stopping rule, $|C_I| > 4\arb$,
and by Lemma~\ref{lem:interval}(i), $\arb|C_I| < 2t_I$. Together these
imply $t_I > 2\arb^2$. Since also $|C_I|\le n$, every non-leaf interval
satisfies $\arb|C_I| \le \min\{2t_I,\, \arb n\}$.

Intervals of a given length $t$ lie at the same level of the hierarchy, so
their step sets are pairwise disjoint and there are at most $T'/t$ of
them. Thus all non-leaf intervals of length $t$ contribute at most
\[
  \frac{T'}{t}\cdot\min\{2t,\, \arb n\}
  \;=\; T'\cdot\min\{2,\, \arb n/t\}
\]
to the sum. Every interval length is a power of two, and only lengths
$t > 2\arb^2$ occur at non-leaf intervals. The lengths $t\ge \arb n$
contribute at most $T'(1+\frac{1}{2}+\frac{1}{4}+\cdots) = 2T'$,
because the smallest of them has $\arb n/t\le 1$ and each larger one
halves $\arb n/t$. Each length $t$ with $2\arb^2 < t < \arb n$
contributes at most $2T'$, and since $\arb n/(2\arb^2) = n/(2\arb)$,
there are at most $\log(n/\arb)$ such power-of-two lengths.
Adding the two ranges gives
$\sum_{I\text{ non-leaf}} \arb|C_I| \le 2T'(1+\log(n/\arb)) = 2T'H$,
which is $O(TH)$.
\end{proof}

\section{Constructing the Offline Orientations}\label{sec:offline}

We now construct the offline sequence $O_0,\ldots,O_T$ for
Proposition~\ref{prop:offline} by performing a single chronological
sweep over the peeling hierarchy constructed in
Section~\ref{sec:hierarchy}. The sweep maintains a \emph{current
orientation} of the current graph, starting from the empty orientation
$O_0$ of $G_0$.

Recall from Section~\ref{sec:hierarchy} that at each interval $I$, the
edges \emph{reserved} at $I$ form the multigraph $M_I$ of all edges in
$\mathcal{G}_I[V_I]$ incident to the peeled set $P_I$ (both edges inside
$P_I$ and crossing edges between $P_I$ and the core $C_I$). When the
sweep enters $I$, it chooses an orientation $\pi_I$ of $M_I$ and keeps
those directions fixed throughout $I$, including for future edges
inserted later in $I$. Since $M_I$ is a multigraph, $\pi_I$ directs each
edge independently even if the same vertex pair is deleted and
reinserted during $I$. We call an orientation of $M_I$ \emp{valid} if
it satisfies the following properties:
\begin{enumerate}[label=(P\arabic*),leftmargin=3em]
  \item\label{prop:P1} Every crossing edge points from $P_I$ into
  $C_I$.
  \item\label{prop:P2} Every vertex of $P_I$ has outdegree at most
  $4\arb$ in $M_I$ (counting parallel edges with multiplicity).
\end{enumerate}
Because~\ref{prop:P2} bounds outdegrees across all edges of $M_I$
simultaneously (even edges that are never live at the same time), fixing
a valid orientation of $M_I$ on entry lets us orient future reserved
edges in advance without ever flipping them later during $I$. By
Lemma~\ref{lem:interval}(ii), the peeling orientation of $M_I$ is always
valid.

Section~\ref{sec:sweep} defines the recursive sweep for any choice of
valid orientations $\pi_I$ and proves that it maintains
$4\arb$-orientations. Section~\ref{sec:repair} constructs each $\pi_I$
via shortest-path repairs to keep flips small, Section~\ref{sec:entry}
uses the $4\arb$ entry bound from Section~\ref{sec:sweep} to bound
forced crossing edges and total excess, and Section~\ref{sec:flips}
combines these bounds to prove Proposition~\ref{prop:offline}.

\subsection{The Recursive Sweep}\label{sec:sweep}

The sweep traverses the hierarchy in pre-order, visiting each interval's
left child before its right child so that the leaves execute steps
$1,\ldots,T'$ in chronological order. On entering an interval $I$, it
locks in a valid orientation $\pi_I$ of $M_I$ by flipping any
disagreeing live edges, and recursive calls inside $I$ never alter those
edges because they touch only vertices in $C_I$. At a leaf $I$, each
inserted edge either takes its pre-assigned direction from the interval
on the root-to-$I$ path where it is reserved or has both endpoints in
$C_I$, where $|C_I|\le 4\arb$ lets us direct it arbitrarily. Starting
from $O_0$, the sweep executes $\Visit([0,T'])$, defined below.

\begin{center}
\fbox{\begin{minipage}{0.94\textwidth}
\vspace{2pt}
\textbf{Procedure} $\Visit(I)$ for an interval $I=[\ell,r]$, called when
the current graph is $G_\ell$:
\begin{enumerate}[label=\textbf{Step \arabic*.},leftmargin=4.2em,topsep=3pt]
  \item Choose a valid orientation $\pi_I$ of $M_I$ (constructed in
  Section~\ref{sec:repair}). For every edge of the current graph
  $G_\ell$ that is reserved at $I$ and disagrees with $\pi_I$, flip
  its direction in the current orientation.
  \item \emph{If $I$ is a non-leaf interval} with children $L=[\ell,m]$
  and $R=[m,r]$, call $\Visit(L)$ and then $\Visit(R)$.\\
  \emph{If $I$ is a leaf}, perform steps $\ell+1,\ldots,r$ in order:
  \begin{itemize}[leftmargin=1.6em,topsep=2pt]
    \item On a deletion, remove the deleted edge.
    \item On an insertion of an edge $e$, direct $e$ according to
    $\pi_K$ if $e$ is reserved at an interval $K$ on the path from the root
    to $I$, and direct $e$ arbitrarily otherwise.
    \item On an idle step, do nothing.
    \item After step $t$, if $t\le T$, record the current orientation
    as $O_t$.
  \end{itemize}
\end{enumerate}
\vspace{2pt}
\end{minipage}}
\end{center}

Because $\Visit(L)$ transforms $G_\ell$ into $G_m$, the subsequent
call $\Visit(R)$ starts at $G_m$ and ends at $G_r$. By induction, the
sweep executes steps $1,\ldots,T'$ in order and records an orientation
$O_t$ of each snapshot $G_t$. In Step~2 at a leaf $I$, an inserted
edge $e$ is live at the snapshot right after its insertion and
therefore belongs to $\mathcal{G}_I$. By Observation~\ref{obs:once}, either $e$
is reserved at a unique interval $K$ on the path from the root to $I$
(whose orientation $\pi_K$ of $M_K$ was already chosen before Step~2 of $\Visit(I)$
begins), or both endpoints of $e$ lie in $C_I$.

\begin{lemma}[Correctness of the sweep]\label{lem:sweep}
For any execution of the sweep in which Step~1 produces a valid
orientation $\pi_I$ of $M_I$ (possibly depending on the current
orientation), the following hold:
\begin{enumerate}[label=(\roman*)]
  \item At the start of the sweep and after every Step~1 and every leaf
  step, every vertex has outdegree at most $4\arb$ in the current
  orientation. In particular, $O_0,\ldots,O_T$ are
  $4\arb$-orientations.
  \item The sequence $O_0,\ldots,O_T$ has at most $\sum_I \rho_I$ flips,
  where $\rho_I$ is the number of live edges flipped in Step~1 of
  $\Visit(I)$.
\end{enumerate}
\end{lemma}

\begin{proof}
(ii) Step~2 never flips an edge that remains in the graph. Hence for
each flip $(t,e)$, Step~1 of some call must flip $e$ between the
recording of $O_{t-1}$ and the recording of $O_t$. Because the segments
of the sweep between consecutive recordings are disjoint, distinct flips
$(t,e)$ charge to distinct Step~1 flips, so there are at most
$\sum_I \rho_I$ flips in total.

(i) Call an interval $I$ \emph{active} from the end of Step~1 of $\Visit(I)$
until $\Visit(I)$ returns. Two facts hold throughout the sweep.

(F1) \emph{Every live edge reserved at an active interval $I$ agrees with
$\pi_I$.} Step~1 of $\Visit(I)$ enforces this for the edges live at
$G_\ell$. An edge reserved at $I$ that is inserted later during $I$
receives its direction from $\pi_I$ in Step~2 of a leaf. Every later
Step~1 during $\Visit(I)$ belongs to a proper descendant $K$ of $I$ and
flips only edges with both endpoints in $V_K\subseteq C_I$, which are
not reserved at $I$.

(F2) \emph{While $\Visit(I)$ runs, every live edge between a vertex
$v\in V_I$ and a vertex $w\notin V_I$ points into $v$.} The available
sets shrink along the path from the root to $I$, so $w\in P_J$ for some
proper ancestor $J$ of $I$, while $v\in V_I\subseteq C_J$. The current
graph is a snapshot of $J$, so $vw$ is a crossing edge reserved at $J$.
Since $J$ is active, (F1) and~\ref{prop:P1} show that it points into
$C_J$.

We prove~(i) by induction over the sweep. Initially $G_0$ is empty, and
deletions never increase outdegrees. Step~1 of $\Visit(I)$ flips only
edges reserved at $I$, whose endpoints lie in $V_I$, and it directs
every crossing edge into $C_I$. Hence it never increases the outdegree
of a vertex outside $P_I$. A vertex $v\in P_I$ has all its outgoing
edges inside $V_I$ by~(F2), and every live edge between $v$ and $V_I$
is reserved at $I$. By~(F1) and~\ref{prop:P2}, $v$ has at most $4\arb$
outgoing edges after Step~1.

Now suppose a leaf $I$ inserts an edge $e$. Only the outdegree of
the tail of $e$ changes. If $e$ is reserved at an interval $K$ on the path
from the root to $I$, its tail lies in $P_K$ (by~\ref{prop:P1}), and
the same argument with $K$ in place of $I$ bounds the tail's outdegree
by $4\arb$.
Otherwise both endpoints of $e$ lie in $C_I$. By~(F2), and by~(F1)
and~\ref{prop:P1} for $I$, every outgoing edge of the tail ends in $C_I$.
Since the graph is simple and $|C_I|\le 4\arb$, the tail has at most
$4\arb-1$ outgoing edges.
\end{proof}

\subsection{Repairing Overfull Vertices}\label{sec:repair}

We now specify how to construct the valid orientation $\pi_I$ of $M_I$
used in Step~1 of $\Visit(I)$ for an interval $I=[\ell,r]$. Partition the edges of $M_I$ into \emph{live}
edges (those live at $G_\ell$, hence present in the current graph) and
\emph{future} edges (those inserted at a step of $I$). First form an \emph{initial orientation} of $M_I$ using
two rules:
\begin{enumerate}[label=(\alph*),leftmargin=2.5em]
  \item Every crossing edge and every future edge takes its direction
  from the peeling orientation (Lemma~\ref{lem:interval}(ii)). In
  particular, every crossing edge points from $P_I$ into $C_I$.
  \item Every live edge inside $P_I$ keeps its current direction.
\end{enumerate}
A live crossing edge that currently points out of $C_I$ (i.e., from $C_I$ to
$P_I$) must be flipped under rule~(a). We call such an edge a \emp{forced
crossing edge}. Let $w_I$ be the number of forced crossing edges at
$I$, let $f_I$ be the number of future edges in $M_I$, and let
\[
  k_I \;=\; \sum_{v\in P_I} \max\{0,\; d^+(v) - 4\arb\}
\]
be the initial \emp{excess} at $I$, where $d^+(v)$ denotes the
outdegree of $v$ in $M_I$ under the initial orientation. At the root,
$G_0$ is empty and no edges are live, so rule~(a) produces the peeling
orientation itself, which already satisfies~\ref{prop:P1}
and~\ref{prop:P2}. Thus
$w_{\mathrm{root}} = k_{\mathrm{root}} = 0$, and no live edges are
flipped at the root.

At a general interval $I$, the initial orientation satisfies~\ref{prop:P1}
by rule~(a), but a vertex in $P_I$ may have outdegree greater than
$4\arb$ because rule~(a) can add outgoing forced crossing edges and
future edges on top of the live edges already leaving it in the current
orientation. Call a vertex $v\in P_I$ \emp{overfull} if its outdegree
in $M_I$ is strictly greater than $4\arb$, \emp{full} if it equals $4\arb$,
and \emp{underfull} if it is strictly less than $4\arb$. A \emp{repair
path} is a shortest directed path among all directed paths in $M_I$
that start at an overfull vertex, end at an underfull vertex, and use
only edges inside $P_I$. A \emph{repair step} flips every edge on a
repair path.

Because a shortest directed path is simple (it visits no vertex
twice), flipping it decreases the outdegree of its starting vertex by
$1$, increases the outdegree of its ending vertex by $1$ (to at most
$4\arb$), and leaves the outdegree of every intermediate vertex
unchanged. Because the path stays inside $P_I$, no crossing edge is
flipped and~\ref{prop:P1} continues to hold. Hence each repair step
reduces the total excess $\sum_{v\in P_I}\max\{0, d^+(v)-4\arb\}$ by
exactly $1$.

Starting from the initial orientation of $M_I$, we perform $k_I$ repair
steps and output the resulting orientation as $\pi_I$, following
Hiken and Wein's batch out-degree reduction~\cite[Lemma~3.1]{hw}.
Lemma~\ref{lem:paths}, which we prove next, adapts their lemma to our
setting and shows that a repair path always exists while excess remains.
After $k_I$ steps the excess is $0$, so~\ref{prop:P2} holds and $\pi_I$
is a valid orientation of $M_I$. When Step~1 of $\Visit(I)$ applies
$\pi_I$ to the current graph $G_\ell$, a live edge of $M_I$ disagrees
with $\pi_I$ (and is flipped) only if it is a forced crossing edge or
lies on at least one repair path. Therefore
\begin{equation}\label{eq:cost}
  \rho_I \;\le\; w_I + (\text{total number of edges on the $k_I$ repair
  paths at $I$}).
\end{equation}

\begin{figure}[t]
\centering
\begin{tikzpicture}[scale=0.95, font=\small, >={Stealth[length=5pt]},
    full/.style={circle, fill=black!85, inner sep=2.0pt},
    over/.style={circle, fill=red!78!black, inner sep=2.6pt},
    under/.style={circle, draw=teal!75!black, line width=1.2pt,
      fill=white, inner sep=2.2pt},
    corev/.style={circle, draw=blue!65!black, thick, fill=blue!22,
      inner sep=2.0pt},
    e/.style={->, black!75, shorten >=2.2pt, shorten <=2.2pt},
    rp/.style={->, line width=1.8pt, orange!85!black,
      shorten >=2.2pt, shorten <=2.2pt}]
  \draw[rounded corners=10pt, thick, fill=gray!8]
    (0,-0.40) rectangle (9.6,3.55);
  \node[anchor=north east] at (9.45,3.44) {$P_I$};

  \draw[rounded corners=14pt, fill=orange!9, draw=orange!55!black]
    (0.35,-0.08) rectangle (7.45,3.24);
  \draw[rounded corners=12pt, fill=orange!19, draw=orange!60!black]
    (0.60,0.20) rectangle (5.05,2.96);
  \draw[rounded corners=10pt, fill=orange!33, draw=orange!65!black]
    (0.85,0.48) rectangle (2.55,2.68);

  \node[font=\footnotesize] at (1.22,2.44) {$Z_0$};
  \node[font=\footnotesize] at (3.25,2.72) {$Z_1$};
  \node[font=\footnotesize] at (5.65,3.00) {$Z_2$};

  \draw[rounded corners=10pt, thick, fill=blue!7]
    (10.50,-0.40) rectangle (12.60,3.55);
  \node at (11.55,3.20) {$C_I$};

  \node[over]  (s1) at (1.80,1.95) {};
  \node[over]  (s2) at (1.80,1.00) {};
  \node[full]  (a1) at (3.95,2.30) {};
  \node[full]  (a2) at (3.95,1.50) {};
  \node[full]  (a3) at (3.95,0.72) {};
  \node[full]  (b1) at (6.35,2.45) {};
  \node[full]  (b2) at (6.35,1.55) {};
  \node[under] (z)  at (6.35,0.62) {};
  \node[full]  (c1) at (8.55,1.88) {};
  \node[corev] (p1) at (11.35,2.35) {};
  \node[corev] (p2) at (11.35,0.82) {};

  \draw[e]  (s1) -- (a1);
  \draw[e]  (s1) -- (a2);
  \draw[e]  (s2) -- (a2);
  \draw[rp] (s2) -- (a3);
  \draw[e]  (a1) -- (b1);
  \draw[e]  (a2) -- (b1);
  \draw[e]  (a2) -- (b2);
  \draw[rp] (a3) -- (z);
  \draw[e]  (b1) -- (c1);
  \draw[e]  (b2) -- (c1);

  \draw[e]  (b1) to[bend left=15] (p1);
  \draw[e]  (c1) -- (p1);
  \draw[e]  (z)  to[bend right=6] (p2);

  \node[over] (lg1) at (0.30,-0.92) {};
  \node[right=3pt of lg1, font=\footnotesize] (lg1t)
    {overfull ($d^+>4\arb$)};
  \node[full, right=14pt of lg1t] (lg2) {};
  \node[right=3pt of lg2, font=\footnotesize] (lg2t)
    {full ($d^+=4\arb$)};
  \node[under, right=14pt of lg2t] (lg3) {};
  \node[right=3pt of lg3, font=\footnotesize] (lg3t)
    {underfull ($d^+<4\arb$)};
  \node[right=14pt of lg3t, inner sep=0pt] (lg4a) {};
  \node[right=20pt of lg4a, inner sep=0pt] (lg4b) {};
  \draw[rp, shorten >=0pt, shorten <=0pt] (lg4a) -- (lg4b);
  \node[right=3pt of lg4b, font=\footnotesize]
    {repair path (flipped)};
\end{tikzpicture}
\caption{Simultaneous multi-source BFS in the proof of
Lemma~\ref{lem:paths}. Starting from all overfull vertices $Z_0$ at
once, $Z_i$ consists of the vertices in $P_I$ reachable within $i$
directed hops inside $P_I$. Every edge of $M_I$ leaving $Z_i$ ends in
$Z_{i+1}$ or in $C_I$. When $Z_i$ contains no underfull vertex,
comparing outgoing edges against~\eqref{eq:sparse} forces
$4\arb|Z_i|+j \le 3\arb|Z_{i+1}|$. The highlighted shortest path to the
first underfull vertex is flipped.}
\label{fig:repair}
\end{figure}
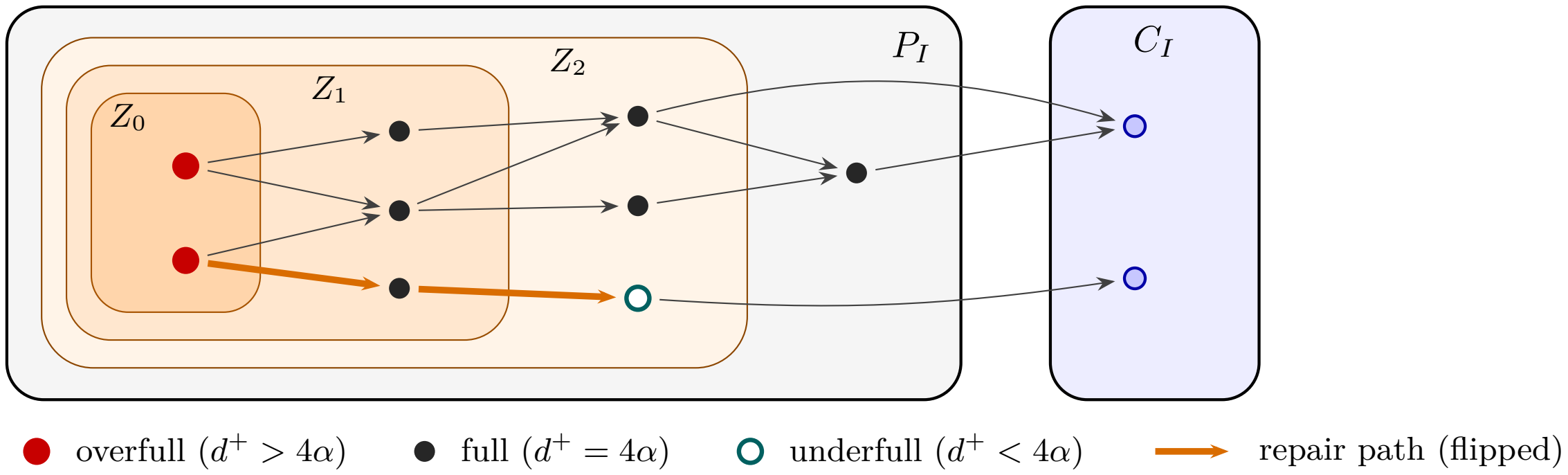

\begin{lemma}[Batched repair paths, adapted from~{\cite[Lemma~3.1]{hw}}]\label{lem:paths}
Let $I$ be any interval in the hierarchy. In every orientation of $M_I$ that
satisfies~\ref{prop:P1} and has at least one overfull vertex, a repair
path exists. In particular, the $k_I$ repair steps always terminate with
a valid orientation $\pi_I$ of $M_I$. For every integer $h\ge 0$, at most
$3\arb|P_I|(3/4)^h$ of the $k_I$ repair paths used to construct $\pi_I$
have more than $h$ edges.
\end{lemma}

\begin{proof}
Consider any orientation of $M_I$ satisfying~\ref{prop:P1} with total
excess $j\ge 1$. Let $Z_0\subseteq P_I$ be the (nonempty) set of all
overfull vertices. For each $i\ge 0$, let $Z_i\subseteq P_I$ be the
set of vertices reachable from $Z_0$ by a directed path of at most $i$
edges using only edges inside $P_I$ (Figure~\ref{fig:repair}). Then
$Z_0\subseteq Z_1\subseteq\cdots\subseteq P_I$.

Every edge of $M_I$ whose tail lies in $Z_i$ either is a crossing edge
(so its head lies in $C_I$ by~\ref{prop:P1}) or lies inside $P_I$ (so
its head is reachable from $Z_0$ in at most $i+1$ hops and hence lies
in $Z_{i+1}$). Since $Z_i\subseteq Z_{i+1}$, all such edges have both
endpoints in $Z_{i+1}\cup C_I$. By~\eqref{eq:sparse}, there are at
most $3\arb|Z_{i+1}|$ of them.

Now suppose that $Z_i$ contains no underfull vertex. Then every vertex
$v\in Z_i$ has outdegree $d^+(v)\ge 4\arb$, and because $Z_0\subseteq Z_i$
contains all overfull vertices, the total number of edges with tail in
$Z_i$ is
\[
  \sum_{v\in Z_i} d^+(v)
  \;=\; 4\arb|Z_i| + \sum_{v\in Z_0} \bigl(d^+(v) - 4\arb\bigr)
  \;=\; 4\arb|Z_i| + j.
\]
Comparing the two counts gives
\begin{equation}\label{eq:growth}
  4\arb|Z_i| + j \;\le\; 3\arb|Z_{i+1}|.
\end{equation}
Because $j\ge 1$, this implies $3\arb|Z_{i+1}| > 3\arb|Z_i|$, so
$|Z_{i+1}| > |Z_i|$. Since $Z_0\subseteq Z_1\subseteq\cdots\subseteq P_I$
and $P_I$ is finite, the sets cannot grow strictly forever. Hence some
$Z_i$ must contain an underfull vertex, so a repair path exists.

Next, fix an integer $h\ge 0$ and suppose the repair path at a step
with remaining excess $j$ has strictly more than $h$ edges. Then $Z_h$
contains no underfull vertex, and neither do its subsets
$Z_0,\ldots,Z_{h-1}$. Applying~\eqref{eq:growth} with $i=0$ gives
$j\le 3\arb|Z_1|$. For each $i\in\{1,\ldots,h\}$ (if $h\ge 1$),
\eqref{eq:growth} gives $4\arb|Z_i| \le 3\arb|Z_{i+1}|$, or
$|Z_i| \le \frac{3}{4}|Z_{i+1}|$. Chaining these inequalities yields
\[
  j \;\le\; 3\arb|Z_1|
    \;\le\; 3\arb\Bigl(\frac{3}{4}\Bigr)^h |Z_{h+1}|
    \;\le\; 3\arb|P_I|\Bigl(\frac{3}{4}\Bigr)^h.
\]
Across the $k_I$ repair steps at $I$, the remaining excess takes the
distinct integer values $k_I, k_I-1, \ldots, 1$. Only steps whose
remaining excess satisfies $j\le 3\arb|P_I|(3/4)^h$ can have a repair
path with more than $h$ edges, so at most $3\arb|P_I|(3/4)^h$ such steps
occur.
\end{proof}

\paragraph{Relation to Hiken and Wein~\cite[Lemma~3.1]{hw}.}
Lemma~\ref{lem:paths} uses the same multi-source repair and geometric
BFS growth as Hiken and Wein's batch out-degree
reduction~\cite[Lemma~3.1]{hw}. Because our multigraph $M_I$ aggregates
edges across $I$ (so it need not have arboricity $\arb$), we adapt
their argument to use the $3\arb$-peeling bound~\eqref{eq:sparse} with
a uniform outdegree cap of $4\arb$ on $P_I$. Our self-contained
presentation also somewhat streamlines the analysis. Counting the $j$ excess
edges in the first layer ($j\le 3\arb|Z_1|$) avoids needing an upper
bound on initial outdegrees, and stating a tail bound on paths longer
than $h$ lets Section~\ref{sec:flips} pool counts across all intervals
into a single geometric series.

\subsection{Bounding Forced Crossing Edges and Total Excess}\label{sec:entry}

To bound the total number of flips via~\eqref{eq:cost}, we next show
that the counts of future edges ($f_I$), forced crossing edges ($w_I$),
and initial excess ($k_I$) each sum to $O(T)$ across the hierarchy. The
key fact we need is that every vertex enters each call $\Visit(I)$ with
outdegree at most $4\arb$ in the current orientation. Indeed,
Lemma~\ref{lem:paths} guarantees that our repair construction always
produces a valid orientation of $M_I$, so Lemma~\ref{lem:sweep}(i)
applies to the sweep. Because every call $\Visit(I)$ begins at the start
of the sweep, right after Step~1 of its parent, or right after a leaf
step, Lemma~\ref{lem:sweep}(i) ensures outdegree at most $4\arb$ right
before every call.

\begin{lemma}[Forced crossing edges and initial excess]\label{lem:entry}
Summed over all intervals in the hierarchy,
\[
  \sum_{I} f_I \;\le\; T,
  \qquad
  \sum_{I} w_I \;=\; O(T),
  \qquad
  \sum_{I} k_I \;=\; O(T).
\]
\end{lemma}

\begin{proof}
\emph{Future edges.}
Consider any edge $e$ inserted at step $s$, and let $L_s$ be the
unique leaf containing step $s$. Because $e$ is live at $G_s$, it is
an edge of $\mathcal{G}_{L_s}$. Any interval $I$ for which $e$ is a future edge of
$M_I$ contains step $s$ (so $I$ lies on the path from the root to
$L_s$) and reserves $e$. By Observation~\ref{obs:once} applied to
$L_s$, at most one interval on that path reserves $e$. Hence each of the
at most $T$ inserted edges contributes to at most one count $f_I$, so
$\sum_I f_I \le T$.

\emph{Forced crossing edges.}
At the root $w_{\mathrm{root}}=0$. Let $I=[\ell,r]$ be a non-root interval
with parent $J$ and sibling $I'$, and let $e=(u\to v)$ be a forced
crossing edge at $I$. When $\Visit(I)$ is called, $e$ is live at
$G_\ell$ and points from $u\in C_I$ to
$v\in P_I = V_I\setminus C_I = C_J\setminus C_I$. There are two cases
(Figure~\ref{fig:forced}):
\begin{itemize}
  \item \emph{Case 1: $u\in C_{I'}$.} Then $u\in C_I\cap C_{I'}=Y_J$.
  By Lemma~\ref{lem:sweep}(i), $u$ has at most $4\arb$ outgoing edges in
  the current orientation when $\Visit(I)$ is called. Summing over
  $u\in Y_J$, at most $4\arb|Y_J|$ forced crossing edges at $I$ fall in
  this case.
  \item \emph{Case 2: $u\notin C_{I'}$.} Both endpoints $u, v$ lie in
  $C_J$, and $G_\ell$ is a snapshot of $I$ and therefore of $J$, so
  $e\in E_J$. Yet $e\notin E_I$ (because $v\notin C_I$) and
  $e\notin E_{I'}$ (because $u\notin C_{I'}$). Hence
  $e\in E_J\setminus(E_I\cup E_{I'}) = N_J$, so at most $|N_J|$ forced
  crossing edges at $I$ fall in this case.
\end{itemize}
Thus $w_I \le 4\arb|Y_J| + |N_J|$. Summing over both children of every
non-leaf interval $J$ and applying Lemma~\ref{lem:count} gives
\[
  \sum_{I} w_I
  \;\le\; \sum_{J\text{ non-leaf}} \bigl(8\arb|Y_J| + 2|N_J|\bigr)
  \;=\; O(T).
\]

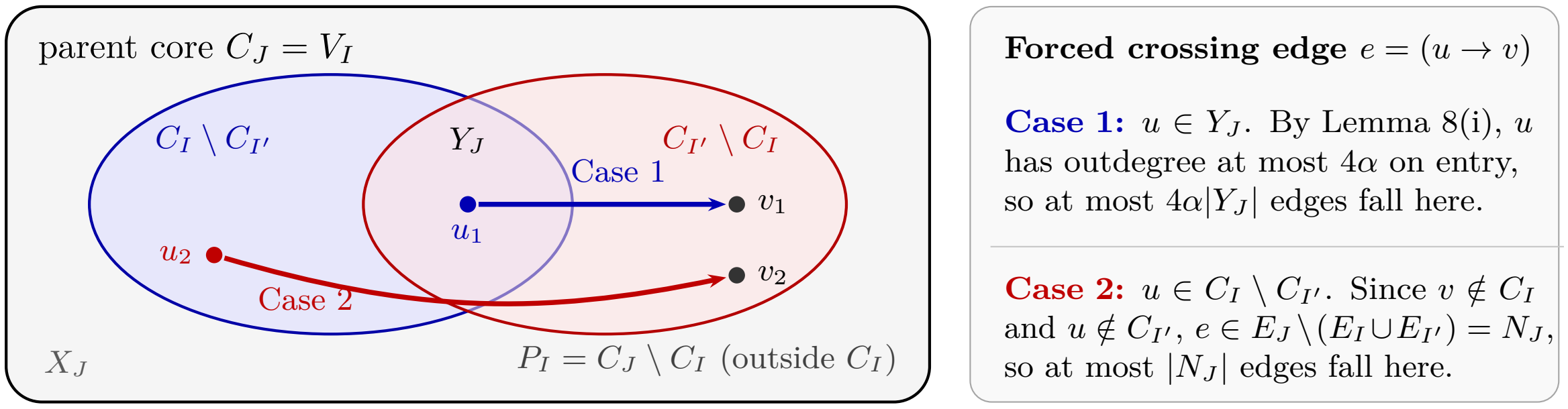
\begin{figure}[t]
\centering
\begin{tikzpicture}[font=\small, >={Stealth[length=5pt]}]
  \draw[rounded corners=10pt, thick, fill=gray!8]
    (0,0) rectangle (9.1,3.90);
  \node[anchor=north west] at (0.18,3.77) {parent core $C_J = V_I$};
  \node[anchor=south west, font=\footnotesize, black!65] at (0.24,0.12)
    {$X_J$};
  \node[anchor=south east, font=\footnotesize, black!75] at (8.92,0.12)
    {$P_I = C_J\setminus C_I$ (outside $C_I$)};

  \draw[thick, blue!65!black, fill=blue!13, fill opacity=0.60]
    (3.20,1.95) ellipse (2.38cm and 1.28cm);
  \draw[thick, red!70!black, fill=red!11, fill opacity=0.52]
    (5.90,1.95) ellipse (2.38cm and 1.28cm);

  \node[font=\footnotesize, blue!65!black] at (2.05,2.58)
    {$C_I\setminus C_{I'}$};
  \node[font=\footnotesize] at (4.55,2.58) {$Y_J$};
  \node[font=\footnotesize, red!70!black] at (7.05,2.58)
    {$C_{I'}\setminus C_I$};

  \fill[blue!70!black] (4.55,1.95) circle (2.3pt) coordinate (u1);
  \node[below=2pt, font=\footnotesize, blue!70!black] at (u1) {$u_1$};
  \fill[black!80]      (7.20,1.95) circle (2.3pt) coordinate (v1);
  \node[right=2pt, font=\footnotesize] at (v1) {$v_1$};

  \fill[red!75!black]  (2.05,1.45) circle (2.3pt) coordinate (u2);
  \node[left=2pt, font=\footnotesize, red!75!black] at (u2) {$u_2$};
  \fill[black!80]      (7.20,1.25) circle (2.3pt) coordinate (v2);
  \node[right=2pt, font=\footnotesize] at (v2) {$v_2$};

  \draw[->, line width=1.4pt, blue!70!black,
        shorten >=3pt, shorten <=3pt] (u1) -- (v1)
    node[pos=0.56, above=2pt, font=\footnotesize] {Case 1};
  \draw[->, line width=1.4pt, red!75!black,
        shorten >=3pt, shorten <=3pt]
    (u2) to[bend right=14] (v2);
  \node[font=\footnotesize, red!75!black] at (2.95,1.02) {Case 2};

  \begin{scope}[xshift=9.50cm, yshift=0.0cm]
    \draw[rounded corners=6pt, draw=black!35, fill=gray!5]
      (0,0) rectangle (5.80,3.90);
    \node[anchor=north west, font=\footnotesize\bfseries] (ftitle)
      at (0.20,3.76) {Forced crossing edge $e=(u\to v)$};
    \node[below=4pt of ftitle.south west, anchor=north west,
          font=\footnotesize, text width=5.38cm, align=left] (fc1)
      {\textcolor{blue!70!black}{\textbf{Case 1:}} $u\in Y_J$.
       By Lemma~\ref{lem:sweep}(i), $u$ has outdegree at most $4\arb$
       on entry, so at most $4\arb|Y_J|$ edges fall here.};
    \path (fc1.south west) ++(0,-0.14) coordinate (fdivL);
    \path (fc1.south east) ++(0,-0.14) coordinate (fdivR);
    \draw[black!22] (fdivL) -- (fdivR);
    \node[below=8pt of fc1.south west, anchor=north west,
          font=\footnotesize, text width=5.38cm, align=left] (fc2)
      {\textcolor{red!75!black}{\textbf{Case 2:}}
       $u\in C_I\setminus C_{I'}$. Since $v\notin C_I$ and
       $u\notin C_{I'}$, $e\in E_J\setminus(E_I\cup E_{I'}) = N_J$, so
       at most $|N_J|$ edges fall here.};
  \end{scope}
\end{tikzpicture}
\caption{The two cases for a forced crossing edge $e=(u\to v)$ when
entering a non-root interval $I$ with parent $J$ and sibling $I'$. Here
$u\in C_I$ and $v\in P_I = C_J\setminus C_I$ (anywhere outside the
blue ellipse $C_I$). Either $u$ lies in the sibling overlap $Y_J$
(Case~1) or $e$ is a terminal core edge at $J$ (Case~2).}
\label{fig:forced}
\end{figure}

\emph{Excess.}
Fix an interval $I$ and a vertex $v\in P_I$. By Lemma~\ref{lem:sweep}(i),
at most $4\arb$ live edges have tail $v$ right before Step~1 of
$\Visit(I)$. In the initial orientation of $M_I$, any edge with tail
$v$ is a future edge of $M_I$, a forced crossing edge at $v$, or
(by rules~(a) and~(b)) a live edge that already had tail $v$ before
Step~1. Hence $\max\{0, d^+(v)-4\arb\}$ is at most the number of forced
crossing edges incident to $v$ plus the number of future edges of $M_I$
with tail $v$. Each forced crossing edge has one endpoint in $P_I$, and
each future edge of $M_I$ has its tail in $P_I$ (by rule~(a)).
Summing over $v\in P_I$ gives $k_I \le w_I + f_I$, and summing over
all intervals yields $\sum_I k_I = O(T)$.
\end{proof}

\subsection{Counting the Total Flips}\label{sec:flips}

\begin{proof}[Proof of Proposition~\ref{prop:offline}]
Run the sweep of Section~\ref{sec:sweep}, constructing each
orientation $\pi_I$ of $M_I$ by the repair procedure of
Section~\ref{sec:repair}. By Lemma~\ref{lem:paths}, every constructed
orientation $\pi_I$ is valid, so by
Lemma~\ref{lem:sweep} the recorded sequence $O_0,\ldots,O_T$ consists
of $4\arb$-orientations and has at most $\sum_I \rho_I$ flips.
By~\eqref{eq:cost} and Lemma~\ref{lem:entry},
$\sum_I \rho_I \le \sum_I w_I + \Lambda = O(T) + \Lambda$, where $\Lambda$
is the total number of edges on all repair paths at all intervals.

For each integer $h\ge 0$, let $\lambda_h$ be the number of repair
paths in the entire hierarchy with more than $h$ edges. A path with
$p$ edges is counted once in each of $\lambda_0,\ldots,\lambda_{p-1}$,
so $\Lambda = \sum_{h\ge 0}\lambda_h$. We bound $\lambda_h$ in two ways.
First, $\lambda_h$ is at most the total number of repair paths, which
is $\sum_I k_I = O(T)$ by Lemma~\ref{lem:entry}. Second, the root
performs no repair steps ($k_{\mathrm{root}}=0$), and every non-root
interval $I$ has a parent $J$ with $P_I\subseteq V_I = C_J$. Let
$S = \sum_{J\text{ non-leaf}}\arb|C_J|$, which is $O(TH)$ by
Lemma~\ref{lem:cores}. Since each non-leaf interval has two children,
summing Lemma~\ref{lem:paths} over all non-root intervals gives
\[
  \lambda_h
  \;\le\; \sum_{I\neq\mathrm{root}} 3\arb|P_I|\Bigl(\frac{3}{4}\Bigr)^h
  \;\le\; 6S\Bigl(\frac{3}{4}\Bigr)^h.
\]
Let $h_0 = \lceil\log_{4/3} H\rceil$, so that $(3/4)^{h_0}\le 1/H$.
Using the first bound for $h < h_0$ and the second bound for
$h \ge h_0$ gives
\[
  \Lambda
  \;\le\; h_0\cdot O(T) + 6S\sum_{h\ge h_0}\Bigl(\frac{3}{4}\Bigr)^h
  \;\le\; O(T\,h_0) + \frac{24S}{H}
  \;=\; O\bigl(T(1+\log H)\bigr).
\]
Hence the total number of flips is
$O(T) + \Lambda = O\bigl(T(1+\log H)\bigr) = O\bigl(T(1+\log(1+\log(n/\arb)))\bigr)$.
\end{proof}

\section{Applications and Extensions}\label{sec:remarks}

\paragraph{Dynamic applications.}
Theorem~\ref{thm:main} directly speeds up dynamic graph data structures
that use the Brodal--Fagerberg algorithm as a black box. For
adjacency queries~\cite{bf,htz}, scanning the outgoing adjacency lists
of both endpoints answers any query deterministically in $O(\arb)$
worst-case time and linear space, with
$O\bigl(1+\log(1+\log(n/\arb))\bigr)$ amortized deterministic time for
insertions (and pointer-based deletions) and
$O\bigl(\arb+\log(1+\log(n/\arb))\bigr)$ amortized deterministic time
for deletions given only endpoints. For dynamic maximal matching,
plugging Theorem~\ref{thm:main} into the reduction of
Neiman and Solomon~\cite{ns13}, which tracks each
vertex's free incoming neighbors in $O(1)$ time per edge flip and
$O(\arb)$ time per matching-status change, maintains a maximal matching
(and hence a $2$-approximate vertex cover) deterministically in
$O\bigl(\arb+\log(1+\log(n/\arb))\bigr)$ amortized update time.

\paragraph{Acyclic orientations and forest decomposition.}
Theorem~\ref{thm:main} extends directly to maintaining an acyclic
$9\arb$-orientation and an explicit $9\arb$-forest decomposition with
the same amortized flip and update-time bounds. Alongside the
Brodal--Fagerberg orientation, maintain a total order $\pi$ on $V$
using an order-maintenance data structure~\cite{ds87} that supports
comparisons and moving an element to the end of $\pi$ in $O(1)$
worst-case time. We keep the invariant that every directed edge
$(u\to v)$ satisfies $\pi(u) < \pi(v)$, which ensures acyclicity. On
an edge insertion, orient the edge from its earlier endpoint in $\pi$
to its later endpoint. Whenever a vertex $x$ with outdegree above
$9\arb$ flips all of its outgoing edges, move $x$ to the end of $\pi$.
Every edge incident to $x$ then points into $x$, and all other edges
keep their directions and relative order, preserving the invariant.
Because Lemma~\ref{lem:bf} holds for any initial orientation of newly
inserted edges, the flip and time bounds of Theorem~\ref{thm:main}
carry over verbatim. 

To maintain an explicit $9\arb$-forest
decomposition, store each vertex's outgoing edges in a dynamic array
(using swap-with-last on deletions and clearing the array when a vertex
flips), and assign each edge its array index in $\{1,\ldots,9\arb\}$ at
its tail. For each $i\in\{1,\ldots,9\arb\}$, the edges with index $i$
form a subgraph of an acyclic orientation with maximum outdegree at
most $1$ and therefore form a forest $F_i$, since any undirected cycle
with maximum outdegree at most $1$ must be a directed cycle. Swap-with-last adds at most one forest reassignment per deletion,
and dynamic resizing preserves indices in $O(1)$ amortized time, giving
$O\bigl(1+\log(1+\log(n/\arb))\bigr)$ amortized edge reassignments and
update time after $O(n)$ initialization.

\paragraph{Loopless multigraphs.}
Hiken and Wein~\cite{hw} work in the more general setting of loopless
multigraphs of arboricity at most $\arb$ (parallel edges are allowed).
Our proof uses simplicity of the graph only at a leaf in
Lemma~\ref{lem:sweep}(i), where $|C_I|\le 4\arb$ ensures that every
vertex of $C_I$ has at most $4\arb-1$ live neighbors in $C_I$. To extend
Theorem~\ref{thm:main} to loopless multigraphs, modify the stopping
rule so that an interval $I$ is a leaf only when its core is empty
($C_I=\varnothing$). By Observation~\ref{obs:once}, every edge
live during a leaf is then reserved at the leaf or at one of its
ancestors, so leaves require no separate outdegree argument. A
non-leaf interval now has a nonempty core $C_I$. Because there are no
self-loops and every vertex in $C_I$ has degree greater than $3\arb$, we
have $|C_I|\ge 2$, and Lemma~\ref{lem:interval}(i) gives
$t_I > \frac{1}{2}\arb|C_I| \ge \arb$, so $t_I \ge 2$ and $I$ can still
be bisected. In Lemma~\ref{lem:cores}, the number
$q$ of power-of-two lengths strictly between $\arb$ and $\arb n$ satisfies
$2^{q-1} < n$ when $q\ge 1$, so $q \le 1+\log n$ (this holds for every
integer $\arb\ge 1$, even when $\arb > n$), and the bound of
Lemma~\ref{lem:cores} holds with $H = 2+\log n$. All other steps already count parallel edges
with multiplicity and remain unchanged. Hence the Brodal--Fagerberg
algorithm with threshold $9\arb$ performs $O(1+\log(2+\log n))$
amortized flips per update on loopless multigraphs as well.

\paragraph{Parallel batch-dynamic orientation.}
Blelloch et~al.~\cite{bbdfgh}
gave a parallel batch-dynamic analog of the Brodal--Fagerberg
algorithm (Algorithm~1 of~\cite{bbdfgh}) together with an
offline-to-online reduction~\cite[Lemma~4.2 and Theorem~2.1]{bbdfgh}.
For any sequence of edge-insertion and edge-deletion batches of total
size $T$ (ordering deletions before insertions within any mixed batch),
serializing each batch into single-edge updates preserves the arboricity
bound $\arb$ at every intermediate snapshot. Applying
Proposition~\ref{prop:offline} to the serialized stream and taking the
resulting orientation after each batch therefore yields an offline
$4\arb$-orientation of the batch sequence with
$O\bigl(T(1+\log(1+\log(n/\arb)))\bigr)$ flips.
Plugging this offline bound into~\cite[Lemma~4.2 and
Theorem~2.1]{bbdfgh} (with static orientation bound $3\arb$ and cutoff
$12\arb$) maintains a $15\arb$-orientation and, for a batch of size $b$
(after $O(n)$ initialization), performs
$O\bigl(b\,(1+\log(1+\log(n/\arb)))\bigr)$ amortized edge flips and
amortized expected work, with $O(\log^2 n)$ span for batch insertions
and $O(\log n)$ span for batch deletions. 

\section{Conclusion}

We have shown that the Brodal--Fagerberg algorithm maintains a
$9\arb$-orientation in $O\bigl(1 + \log(1 + \log(n/\arb))\bigr)$
amortized edge flips and time per update. The proof
constructs an offline $4\arb$-orientation by building and recursively sweeping over a top-down peeling
hierarchy over the update stream, and
repairing overfull vertices in batches along shortest paths.

In our analysis of the offline algorithm, the recursive sweep incurs $O(T)$ forced crossing flips and $O(T)$ repair paths in total. The entire
$O\bigl(\log(1+\log(n/\arb))\bigr)$ factor comes from the average length
of the repair paths, which we bound using the
$O\bigl(T(1+\log(n/\arb))\bigr)$ total core size across the hierarchy. 
There are no super-constant amortized lower bounds known for maintaining an $O(\arb)$-orientation, to the best of our knowledge.

Finally, our top-down peeling hierarchy uses only that every subgraph of
each snapshot has density at most $\arb$, decomposing any dynamic sparse
graph stream with $T$ updates into $O(\arb)$-degenerate pieces with
$O(T)$ total boundary overlap and $O\bigl(T(1+\log(n/\arb))\bigr)$ total
weighted core size. This decomposition may be useful for analyzing
recourse in other dynamic sparse-graph problems.

\section*{AI Methodology}

The author worked interactively with Gemini~4 Neon (Google) and Claude Opus~5.5
(Anthropic) to understand prior algorithms, explore proof strategies
that led to the result in this paper, and simplify the argument. The author
guided the models by proposing directions and reviewing their
intermediate steps, and also used them to help revise
and simplify the exposition, draw the figures, and formalize the offline
result in Lean~4~\cite{lean}. The author remains responsible for all
mathematical content in the paper, including the correctness of all
statements and proofs and the accuracy and attribution of all citations.

\end{document}